\documentclass[journal]{IEEEtran}
\usepackage{cite}
\usepackage{amsmath,amssymb,amsfonts}
\usepackage{graphicx}
\usepackage{booktabs}
\usepackage{multirow}
\usepackage{makecell}
\usepackage{threeparttable}
\usepackage{pifont}
\usepackage{wasysym}
\SetSymbolFont{wasy}{bold}{U}{wasy}{m}{n}
\usepackage{xcolor}
\usepackage[most]{tcolorbox}
\usepackage{tikz}
\usepackage{amsthm}
\newtheorem{example}{Example}
\usetikzlibrary{arrows.meta,positioning,fit,calc,shapes.geometric,shapes.misc,backgrounds,shadows}
\usepackage{subcaption}
\usepackage[colorlinks,linkcolor=red,anchorcolor=blue,citecolor=blue]{hyperref}
\usepackage{enumitem}

\newtheorem{lemma}{Lemma}
\newtheorem{theorem}{Theorem}
\theoremstyle{definition}

\newcommand{\Srv}{{\mathcal{S}}}
\newcommand{\Cli}{{\mathcal{C}}}
\definecolor{okgreen}{RGB}{0,140,60}
\definecolor{partorange}{RGB}{235,130,0}
\definecolor{nored}{RGB}{200,30,30}
\definecolor{figblue}{HTML}{2F6BB0}
\tcbset{protoblock/.style={boxrule=0pt,frame hidden,arc=1pt,left=3pt,right=3pt,top=2pt,bottom=2pt,before skip=2pt,after skip=2pt}}
\newcommand{\cmark}{\textcolor{okgreen}{\ding{51}}}
\newcommand{\xmark}{\textcolor{nored}{\ding{55}}}
\newcommand{\pmark}{\textcolor{partorange}{\LEFTcircle}}
\newcommand{\sys}{\textsf{ViSA}}
\newcommand{\F}{\mathbb{F}_p}
\newcommand{\sh}[1]{[\![#1]\!]}
\newcommand{\Sk}{\mathsf{Sk}}
\newcommand{\negl}{\mathsf{negl}}
\newcommand{\PRF}{\mathsf{PRF}}

\begin{document}
\bstctlcite{IEEEexample:BSTcontrol} %

\title{Verifiable Differential Privacy for\texorpdfstring{\\}{ }Secure Aggregation in Malicious Settings}

\author{Fuyi~Wang, Jiahuai~Mao, Yuxin Cao, Wei~Song, Chao Chen, Kok-Leong Ong  
\thanks{F. Wang, C. Chen, K.L. Ong are with School of Accounting, Information Systems and Supply Chain, RMIT University, VIC, Australia (e-mail: \{fuyi.wang,chao.chen,kok-leong.ong2\}@rmit.edu.au).}
\thanks{J. Mao is with The Hong Kong Polytechnic University, Hong Kong (e-mail: jiahuai.mao@polyu.edu.hk).}
\thanks{Y. Cao is with National University of Singapore, Singapore (e-mail: yuxincao22@163.com).}
% National University of Singapore, Singapore
\thanks{W. Song is with Griffith University, QLD, Australia (e-mail: w.song@griffith.edu.au).}}

\markboth{IEEE Transactions on Information Forensics and Security,~Vol.~XX, 2026}%
{Wang \MakeLowercase{\textit{et al.}}: Verifiable Differential Privacy for Secure Aggregation in Malicious Settings}

\maketitle

\begin{abstract}

Distributed differential privacy (DP) with secure aggregation is the de facto approach for privacy-preserving federated learning (FL). Existing systems trust servers to add DP noise correctly and clients to submit valid inputs, exposing privacy and utility to malicious behavior. We present \sys{}, a three-server protocol that makes distributed DP verifiable against one malicious server colluding with any number of clients. First, replicated secret sharing verifies Skellam noise generated from replicated PRF keys for free. The resulting $3\times$ noise-variance overhead is provably optimal for any communication-free noise generation verified by replication. At central-DP utility, \sys{} still provides about $1.8\varepsilon$ against a malicious server for a single release and up to $2.5\varepsilon$ in our FL experiments. Second, clients prove input validity with a distributed fully linear probabilistically checkable proof (FLPCP) whose verification is linear in the shares. Clients send one message, and servers run a constant number of rounds. We prove simulation-based security with abort, statistical soundness, and R\'enyi-DP guarantees. \sys{} aggregates $100$ clients' $16{,}384$-dimensional vectors in $0.97$\,s on a LAN. Compared with the same validation in an optimised maliciously secure MPC framework, it is $6\times$ (LAN) and $20\times$ (WAN) faster and uses $279\times$ less server communication. In client-level DP FL, it matches the accuracy of a trusted central mechanism. With $20\%$ of clients submitting boosted poisoned updates, it stays within $1.7\%$ of clean accuracy, whereas $1\%$ of such clients destroy training without validation. Poisoned updates within the norm bound are accepted by design and cost at most $4.3\%$.
\end{abstract}


\section{Introduction}
\label{sec:intro}

\IEEEPARstart{F}{ederated} learning (FL) computes aggregate statistics over data that never leaves the devices of their owners~\cite{mcmahan2017communication}.
Yet the aggregate still leaks information about individual contributions~\cite{fan2025boosting}. The standard remedy is distributed differential privacy (DP). Clients secret-share or mask their inputs, servers compute the sum with secure aggregation~\cite{bonawitz2017practical,bell2020secure,corrigan2017prio}, and calibrated discrete noise~\cite{canonne2020discrete,kairouz2021distributed,agarwal2021skellam} makes the released value DP~\cite{dwork2006calibrating}.
This combination is deployed at scale and underlies much work on DP FL~\cite{wei2020federated,stevens2022efficient}.

Secure aggregation protects the inputs. The DP guarantee, however, also requires that (i) the noise is actually added with the prescribed distribution, and (ii) every summed input respects the sensitivity bound used to calibrate the noise.
Existing systems simply assume both.
Existing distributed DP schemes generate server-side noise at a designated server or independently at each server~\cite{roychowdhury2020crypte,bohler2020secure}, and offer no way to verify that it is added with the intended distribution without revealing it (\textbf{Gap 1}).
Input validation for secure aggregation~\cite{corrigan2017prio,boneh2019zero,bell2023acorn,rathee2023elsa,lycklama2023rofl} is typically robust only when all servers are honest. A malicious server colluding with clients can thus undermine the validity checks and violate the assumptions of DP calibration (\textbf{Gap 2}).
Generic noise generation inside MPC~\cite{dwork2006our,champion2019securely,eriguchi2021efficient} removes the trust, but its cost grows with the noise magnitude, which is prohibitive for the large Skellam/Gaussian scales used in FL.

\begin{figure*}[t]
\centering
\begin{subfigure}[t]{0.36\textwidth}
\centering
\includegraphics[width=\linewidth]{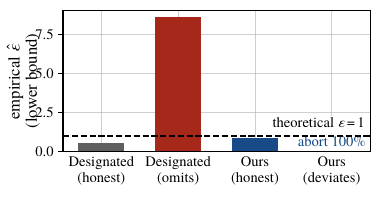}
\vspace{-5mm}
\caption{Noise omission}
\end{subfigure}\hfill
\begin{subfigure}[t]{0.31\textwidth}
\centering
\includegraphics[width=\linewidth]{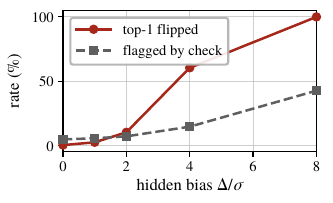}
\vspace{-5mm}
\caption{Bias hidden in noise}
\end{subfigure}\hfill
\begin{subfigure}[t]{0.31\textwidth}
\centering
\includegraphics[width=\linewidth]{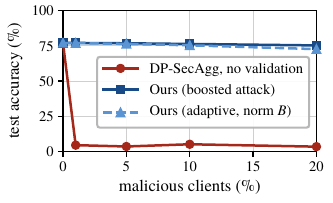}
\vspace{-5mm}
\caption{Input poisoning}
\end{subfigure}
\caption{Pilot study. (a) Empirical privacy loss of a nominally $\varepsilon{=}1$ release when the noise-adding server is honest vs.\ omits its noise. (b) Top-1 flip rate of a DP histogram when a server hides a bias $\Delta$ in its noise, and detection rate of a sum-consistency check. (c) Test accuracy of client-level DP-FL on FEMNIST ($\varepsilon{=}4$) under poisoning clients without input validation vs.\ \sys{}.}
\label{fig:pilot}
\end{figure*}

To quantify the gap we ran three small experiments, summarised in Fig.~\ref{fig:pilot}.
\begin{itemize}[leftmargin=*,topsep=0pt]
\item \textbf{Noise omission for gap 1.}
  With Skellam noise for $(\varepsilon{=}1,\delta{=}10^{-5})$ added by a designated server, a canary-based membership attack~\cite{jagielski2020auditing,nasr2021adversary} attains an empirical lower bound $\hat\varepsilon=0.52$.
  If the server silently omits the noise, it attains $\hat\varepsilon\ge 8.6$, while the output looks normal to every other party.
\item \textbf{Bias hidden in noise for gap 1.}
  For a DP histogram whose top item leads by $15$ ($\approx 3.6\sigma$), a server that adds $+4\sigma$ to the runner-up flips the released top-1 in $60.5\%$ of runs. A consistency check on the released total flags only $14.8\%$ of them.%
\item \textbf{Input poisoning for gap 2.}
  In client-level DP-FL on Federated EMNIST without input validation, $1\%$ of clients submitting boosted, sign-flipped updates reduce test accuracy from $77\%$ to $4.5\%$.
  In the noisy aggregate, such updates are indistinguishable from honest ones. Stealthier attacks such as backdoors~\cite{chen2023fedward,long2024fedcl} are even harder to spot. Input validation bounds their influence through the norm bound but does not remove them.
\end{itemize}

This motivates our question: \emph{Can servers release a differentially private aggregate whose inputs and DP noise remain trustworthy, even if a server colludes with an arbitrary set of clients, at a cost close to plain secure aggregation?}
Answering it faces three mutually restrictive challenges.
(\textbf{C1})~Noise integrity vs.\ noise secrecy: the noise must be unknown to the adversary, yet its correct sampling must be checkable.
(\textbf{C2})~Validity vs.\ efficiency: validating range and norm bounds with generic malicious MPC costs several field elements of server communication per input bit, which dominates aggregation for high-dimensional vectors.
(\textbf{C3})~Client simplicity: FL clients are intermittently available and should send a single message, so validation cannot rely on client interaction.

\sys{} is a three-server, honest-majority protocol over replicated secret sharing (RSS).
Its first observation addresses (C1). In RSS, every share component is held by two servers, and openings are verified by comparing the two copies.
If each noise component is sampled from a replicated PRF key, it is computed by two servers and unknown to the third. The redundancy that verifies the final opening then also enforces its correctness, without a single extra bit of communication.
This costs a factor $3$ in noise variance with respect to a malicious server, which knows two of the three components. We prove that this factor is optimal for any noise generation that is communication-free and verifiable by replication. In contrast, MPC-based samplers~\cite{wei2023securely,fu2024benchmarking,franzese2025secure} verify the noise at a communication cost that grows with the noise scale, and noise generation for Prio-style and verifiable systems~\cite{keeler2023dprio,sun2025vddp,biswas2023interactive} relies on a trusted or interactive noise contributor.
At central-DP utility, \sys{} guarantees $\varepsilon$ against the clients, which see only the released aggregate, and $\approx1.8\varepsilon$ against a malicious server for a single release ($1.8\varepsilon$ to $2.5\varepsilon$ under the subsampled multi-round accounting of our DP-FL experiments).
The second observation addresses (C2) and (C3). The client attaches a \emph{fully linear probabilistically checkable proof} (FLPCP)~\cite{boneh2019zero} of the validity of its shared input. Its verification is linear in the shares, so the servers evaluate it locally and open only $O(\sqrt{\beta dk/w})$ field elements per client. Here $d$ is the input dimension, $k$ the bit length of each coordinate, and $\beta=2^{w}$ the radix used to encode each coordinate with $k/w$ digits of $w$ bits. Verified openings keep the check sound even if a server colludes with the prover, and a radix-$\beta$ digit gadget lets clients trade computation for upload.

Our contributions are as follows.
\begin{itemize}[leftmargin=*,topsep=0pt]
\item We identify a trust gap in distributed DP: neither the noise nor the validity of client inputs can be verified when participants are malicious. We formulate verifiable distributed DP aggregation with a security model that jointly captures privacy, robustness, and noise integrity.
\item We propose \sys{}, a three-server protocol for verifiable distributed DP against one malicious server colluding with arbitrary clients. It verifies distributed noise through RSS without communication and integrates efficient input validation, while keeping the simplicity and efficiency of secure aggregation.
\item We prove simulation-based security, statistical soundness, Rényi-DP guarantees, and the optimality of the variance overhead. We implement \sys{} and evaluate it on several datasets against malicious servers and clients.
\end{itemize}

% Section~\ref{sec:related} reviews related work, and Sections~\ref{sec:prelim} and~\ref{sec:model} give preliminaries and the system model. Sections~\ref{sec:construction} and~\ref{sec:security} present \sys{} and its security analysis. Section~\ref{sec:eval} evaluates it, Section~\ref{sec:discussion} discusses limitations, and Section~\ref{sec:conclusion} concludes.

\section{Related Work}
\label{sec:related}

\subsection{Secure Aggregation and Input Validation}
\label{sec:related-secagg}

Single-server secure aggregation~\cite{bonawitz2017practical,bell2020secure,ma2023flamingo} uses pairwise masking and secret-shared seeds to tolerate dropouts. Clients take part in several rounds per aggregation, and privacy against an actively malicious server needs additional consistency mechanisms.
In multi-server designs such as Prio~\cite{corrigan2017prio} and its standardised successor Prio3 in VDAF~\cite{vdaf}, clients send a single message via additive secret sharing (SS).
None of these systems specifies how DP noise is generated or verified.
Recent FL systems combine privacy with Byzantine resilience~\cite{shu2026trustworthy}, but do not verify DP noise against a malicious server.
Prio introduced secret-shared non-interactive proofs (SNIPs) for input validation, and Boneh et al.~\cite{boneh2019zero} generalised them to the FLPCPs we build on.
In both, \emph{robustness} (i.e., the rejection of invalid inputs) holds only if all servers are honest. A malicious server knows the verification randomness, so it can collude with a client to accept an invalid proof or simply misreport its verification share.
Prio+~\cite{addanki2022prio+} converts Boolean shares with communication linear in the bit length.
ACORN~\cite{bell2023acorn} and RoFL~\cite{lycklama2023rofl} validate norm bounds in single-server aggregation with commitments and zero-knowledge proofs, which requires client interaction.
ELSA~\cite{rathee2023elsa} validates $\ell_2$ norms between two servers with communication linear in $d$.
Gai et al.~\cite{gai2025robust} make the output publicly verifiable with threshold secret sharing and homomorphic encryption (HE), but neither validate inputs nor add DP noise. In short, existing secure aggregation systems either lack input validation or need all servers to be honest for robustness.

\subsection{Differential Privacy for Secure Aggregation}
\label{sec:related-dp}

In distributed DP mechanisms, namely cpSGD~\cite{agarwal2018cpsgd}, the distributed discrete Gaussian~\cite{kairouz2021distributed}, and the distributed Skellam mechanism~\cite{agarwal2021skellam}, each client adds a little discrete noise before secure aggregation, so that the sum carries enough noise for DP.
The guarantee degrades with the fraction of colluding or dropped clients, and nothing prevents an inflated or biased noise share.
Hybrid designs~\cite{stevens2022efficient,wei2020federated} combine threshold cryptography or LWE-based aggregation with client-side noise.
Crypt$\epsilon$~\cite{roychowdhury2020crypte} and MPC-based DP statistics~\cite{bonawitz2017practical} add noise at the servers and assume that the servers follow the protocol. Our pilot study (Fig.~\ref{fig:pilot}) shows what happens when they do not.
A second line of work generates the noise inside MPC, with secure samplers for biased coins~\cite{champion2019securely} and discrete distributions~\cite{eriguchi2021efficient,wei2023securely,franzese2025secure}, benchmarked in~\cite{fu2024benchmarking}.
They verify the noise at an MPC cost of $\Omega(\sigma^2)$ for binomial-style noise, which is impractical for the scales $\sigma^2\approx 10^{8}$--$10^{11}$ that arise after quantisation in FL.
DPrio~\cite{keeler2023dprio} lets the servers select a client-generated noise share, which is cheap but trusts the selected contributor.
\sys{} instead generates verified noise with zero communication, at the price of a provably minimal variance overhead.

Table~\ref{tab:related} summarises the comparison. No prior scheme provides integrity against a malicious server, input validation, and verifiable DP noise against server--client coalitions at the same time.

\begin{table}[t]
\centering
\caption{Comparison with representative prior work. \cmark: provided; \pmark: partially provided; \xmark: not provided. ``Priv.'': technique protecting client inputs. ``Integ.'': output integrity against a malicious server. ``Valid.'': input validation. ``Verif.\ noise'': a deviating noise generator is detected. ``Coal.\ DP'': DP holds against a corrupt server colluding with arbitrarily many clients. ``1-msg'': clients send a single message.}
\label{tab:related}
\vspace{-2mm}
\footnotesize
\setlength{\tabcolsep}{2pt}
\renewcommand{\arraystretch}{1.0}
\resizebox{\columnwidth}{!}{%
\begin{tabular}{l c c c c c c c}
\toprule
\textbf{Scheme} & \textbf{Priv.} & \textbf{Integ.} & \textbf{Valid.} & \textbf{DP} & \makecell{\textbf{Verif.}\\\textbf{noise}} & \makecell{\textbf{Coal.}\\\textbf{DP}} & \textbf{1-msg} \\
\midrule
Flamingo~\cite{ma2023flamingo}              & Mask & \xmark & \xmark & \xmark & --     & --     & \xmark \\
Prio~\cite{corrigan2017prio}                & SS   & \xmark & \cmark & \xmark & --     & --     & \cmark \\
FLPCP~\cite{boneh2019zero}     & SS   & \xmark & \cmark & \xmark & --     & --     & \cmark \\
Prio+~\cite{addanki2022prio+}               & SS   & \xmark & \cmark & \xmark & --     & --     & \cmark \\
ACORN~\cite{bell2023acorn}                  & Mask & \xmark & \cmark & \xmark & --     & --     & \xmark \\
ELSA~\cite{rathee2023elsa}                  & SS   & \xmark & \cmark & \xmark & --     & --     & \cmark \\
RoFL~\cite{lycklama2023rofl}                & Mask & \xmark & \cmark & \xmark & --     & --     & \xmark \\
Gai et al.~\cite{gai2025robust}             & SS+HE & \cmark & \xmark & \xmark & --    & --     & \xmark \\
\midrule
cpSGD~\cite{agarwal2018cpsgd}               & Mask & \xmark & \xmark & \cmark & \xmark & \pmark & \cmark \\
DDGauss~\cite{kairouz2021distributed}       & Mask & \xmark & \xmark & \cmark & \xmark & \pmark & \pmark \\
DSkellam~\cite{agarwal2021skellam}          & Mask & \xmark & \xmark & \cmark & \xmark & \pmark & \pmark \\
Stevens~\cite{stevens2022efficient}  & LWE  & \xmark & \xmark & \cmark & \xmark & \pmark & \pmark \\
Crypt$\epsilon$~\cite{roychowdhury2020crypte} & HE & \xmark & \xmark & \cmark & \xmark & \xmark & \cmark \\
Champion~\cite{champion2019securely} & MPC  & \xmark & \xmark & \cmark & \pmark & \cmark & --     \\
\midrule
\textbf{\sys{} (ours)}                 & RSS  & \cmark & \cmark & \cmark & \cmark & \cmark & \cmark \\
\bottomrule
\end{tabular}%
}
\end{table}

\section{Preliminaries}
\label{sec:prelim}

$\F$ is the prime field with $p=2^{61}-1$, and $[n]=\{1,\cdots,n\}$.
Servers are denoted by $\Srv_0,\Srv_1,\Srv_2$ and a generic server by $\Srv_\theta$; server and component indices are taken modulo $3$. Clients are denoted by $\Cli_1,\cdots,\Cli_n$.
Vectors are bold, $\|\cdot\|_2$ is the Euclidean norm, and $\lambda$ is the security parameter.

\textbf{Replicated secret sharing (RSS).}
A value $x\in\F$ is shared among servers $\Srv_0,\Srv_1,\Srv_2$ by picking components $\sh{x}_0,\sh{x}_1,\sh{x}_2$ with $x=\sh{x}_0+\sh{x}_1+\sh{x}_2$ and giving $\sh{x}=(\sh{x}_\theta,\sh{x}_{\theta+1})$ to $\Srv_\theta$~\cite{araki2016high,wang2024cryptgraph}. We call $\sh{x}_\theta$ the component $\theta$ of $\sh{x}$.
Component $\sh{x}_\theta$ is therefore held by the \emph{two} servers $\Srv_\theta$ and $\Srv_{\theta-1}$ and unknown to $\Srv_{\theta+1}$.
Linear functions, including the addition of public constants to one component, are computed locally.
For pseudorandom RSS~\cite{cramer2005share}, server $\Srv_\theta$ holds the PRF keys $K_\theta$ and $K_{\theta+1}$. The sharing $\sh{r}$ with components $\sh{r}_\theta=\PRF_{K_\theta}(\mathsf{tag})$ ($\theta\in\{0,1,2\}$)
is then obtained without communication. Any single server misses one component, so $r$ is pseudorandom to it.
A client shares a vector $\mathbf{x}$ by sending $\sh{\mathbf{x}}_0$ and $\sh{\mathbf{x}}_1$ as short PRG seeds and $\sh{\mathbf{x}}_2=\mathbf{x}-\sh{\mathbf{x}}_0-\sh{\mathbf{x}}_1$ explicitly.
To open $\sh{x}$, server $\Srv_\theta$ needs its missing component $\sh{x}_{\theta+2}$, which $\Srv_{\theta+1}$ and $\Srv_{\theta+2}$ hold.
$\Srv_{\theta+1}$ sends a value $\tilde v$ claimed to be $\sh{x}_{\theta+2}$, and $\Srv_{\theta+2}$ sends the digest $h_{\theta+2}=H(\sh{x}_{\theta+2})$ for a collision-resistant hash $H$.
$\Srv_\theta$ then outputs
\begin{equation}
\mathsf{Open}_\theta(\sh{x})=
\begin{cases}
\sh{x}_\theta+\sh{x}_{\theta+1}+\tilde v, & \text{if } H(\tilde v)=h_{\theta+2},\\
\bot\ (\text{abort}), & \text{otherwise.}
\end{cases}
\label{eq:open}
\end{equation}
Openings of many values are batched, so the hash costs $\lambda$ bits per batch.

\textbf{Fully linear PCPs (FLPCPs).}
Boneh et al.~\cite{boneh2019zero} show how a prover (i.e., client) holding $x$, shared among verifiers (i.e., servers), proves $\Phi(x)=0$ for an arithmetic circuit $\Phi$ that consists of repeated calls to a low-degree gadget $G$.
Let $G$ have arity $L$ and degree $\deg G$, and let the circuit call $G$ on inputs $\mathbf{a}^{(1)},\cdots,\mathbf{a}^{(N)}\in\F^L$.
The prover defines wire polynomials $A_\ell(X)$ of degree $N$, where $X$ is a formal variable over $\F$, with $A_\ell(t)=a^{(t)}_\ell$ for $t\in[N]$ and a uniformly random $A_\ell(0)$, and sends the proof polynomial $P(X)=G(A_1(X),\cdots,A_L(X))$ of degree $N\deg G$ (as its values at $0,\cdots,N\deg G$) in shared form.
The verifiers perform two checks. (a) They check $\sum_{t\in[N]}P(t)$ against the claimed output, which is linear in the shares. (b) They evaluate $A_\ell(r)$ and $P(r)$ at a random point $r$, which is again linear in the shares, open these values, and check
\begin{equation}
P(r)=G\big(A_1(r),\cdots,A_L(r)\big). \nonumber
\end{equation}
By the Schwartz--Zippel lemma, a false proof survives (b) with probability at most $N\deg G/(p-N\deg G-1)$. Because of the random padding $A_\ell(0)$, the opened values $A_\ell(r)$ are uniform and leak nothing.

\textbf{Differential privacy and the Skellam mechanism.}
A randomised mechanism $\mathcal{M}$ is $(\alpha,\varepsilon(\alpha))$-R\'enyi DP (RDP)~\cite{mironov2017renyi} if $D_\alpha(\mathcal{M}(\mathcal{D})\|\mathcal{M}(\mathcal{D}'))\le\varepsilon(\alpha)$ for all neighbouring datasets $\mathcal{D},\mathcal{D}'$. RDP composes additively and converts to $(\varepsilon,\delta)$-DP~\cite{canonne2020discrete} via
\begin{equation}
\varepsilon=\varepsilon(\alpha)+\log\frac{\alpha-1}{\alpha}-\frac{\log\delta+\log\alpha}{\alpha-1}. \nonumber
\end{equation}
The symmetric Skellam distribution $\Sk(\sigma^2)$ is the law of $Y_1-Y_2$ for independent $Y_1,Y_2\sim\mathsf{Pois}(\sigma^2/2)$. It has mean $0$, variance $\sigma^2$, and is closed under convolution: $\Sk(\sigma_1^2)*\Sk(\sigma_2^2)=\Sk(\sigma_1^2+\sigma_2^2)$.

\begin{figure*}[t]
\centering
\includegraphics[width=\textwidth]{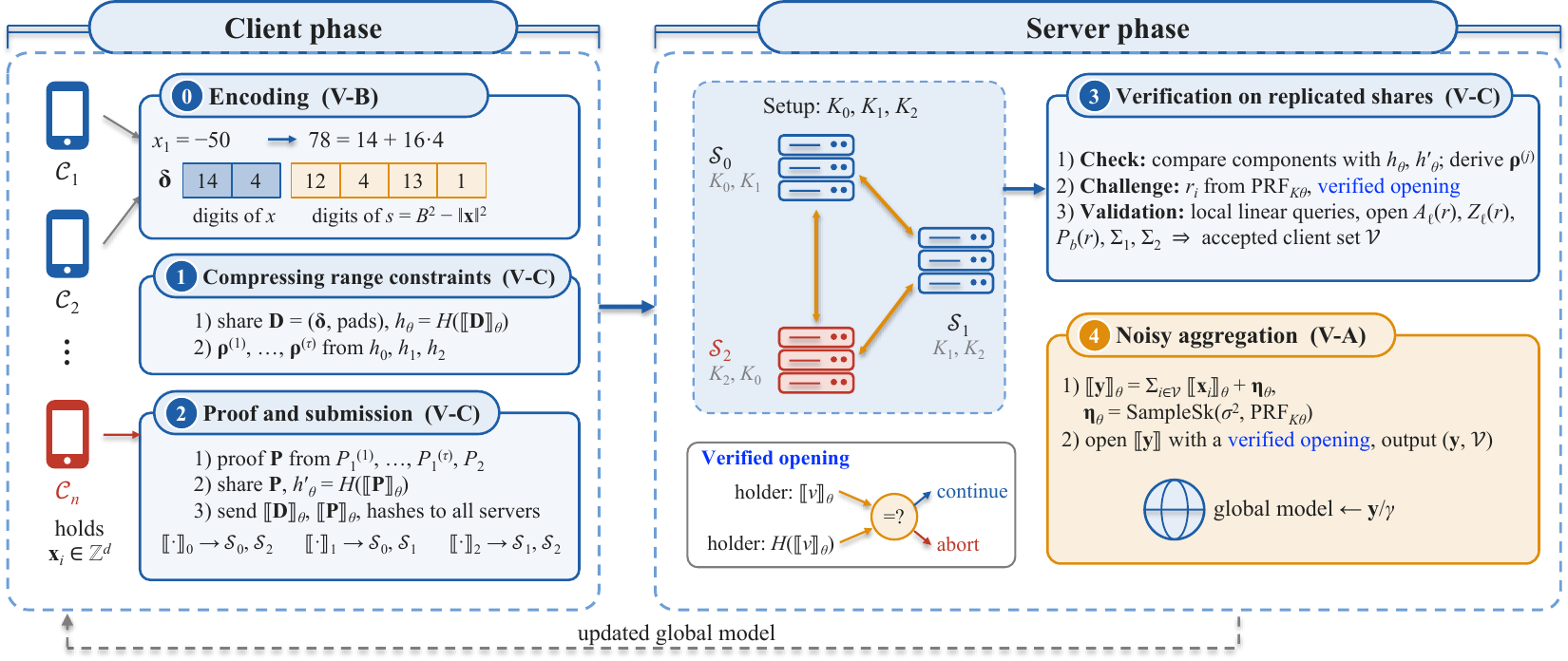}
\vspace{-5mm}
\caption{System overview of \sys{}.  Clients send replicated shares of their radix-$\beta$ encoded inputs with an FLPCP of validity (steps 0--2). The servers verify the proofs, add replicated-PRF Skellam noise and open the noisy aggregate (steps 3--4). }
\label{fig:overview}
\end{figure*}

\begin{lemma}[Skellam mechanism~{\cite{agarwal2021skellam}}]
\label{lem:skellam}
Let $f$ map datasets to $\mathbb{Z}^d$ with $\ell_1$- and $\ell_2$-sensitivity $\Delta_1,\Delta_2$.
Then $f(\mathcal{D})+\boldsymbol{\eta}$ with $\boldsymbol{\eta}\sim\Sk(\sigma^2)^d$ is $(\alpha,\varepsilon_{\Sk}(\alpha,\sigma^2))$-RDP for all integers $\alpha>1$, where
\[
\varepsilon_{\Sk}(\alpha,\sigma^2)=\frac{\alpha\Delta_2^2}{2\sigma^2}+\min\!\Big(\frac{(2\alpha-1)\Delta_2^2+6\Delta_1}{4\sigma^4},\ \frac{3\Delta_1}{2\sigma^2}\Big).
\]
\end{lemma}
For integer vectors with $\|\mathbf{x}\|_2\le B$ we have $\Delta_2=B$ and $\Delta_1\le\min(B^2,\sqrt{d}B)$ under zero-out neighbouring, where the input of one client is replaced by $\mathbf{0}$.
We use zero-out rather than add/remove-one neighbouring because the servers see which clients submit. It keeps the set of participants fixed and protects the content of each contribution.
The leading term equals that of the Gaussian mechanism with variance $\sigma^2$.

\section{System Overview}
\label{sec:model}

\subsection{System Model}
\label{sec:system-model}

As illustrated in Fig.~\ref{fig:overview}, \sys{} involves $n$ clients $\Cli_1,\cdots,\Cli_n$ and three servers $\Srv_0,\Srv_1,\Srv_2$, operated by independent organisations as in deployments of Prio-style systems~\cite{addanki2022prio+,corrigan2017prio}.
Client $\Cli_i$ holds an integer vector $\mathbf{x}_i\in\mathbb{Z}^d$. In FL, it obtains $\mathbf{x}_i$ by \emph{quantising} its real-valued model update $\mathbf{u}_i$: it clips $\mathbf{u}_i$ to $\ell_2$ norm $C$, multiplies it by a public scale $\gamma$, and rounds every coordinate randomly to a neighbouring integer.
Quantisation is the only lossy step. It precedes the protocol, which computes on $\mathbf{x}_i$ exactly.
A round produces $\mathbf{y}=\sum_{i\in\mathcal{V}}\mathbf{x}_i+\boldsymbol{\eta}$, where $\mathcal{V}\subseteq[n]$ is the set of clients with valid inputs and $\boldsymbol{\eta}$ is the DP noise.
The servers release $(\mathbf{y},\mathcal{V})$, and $\mathbf{y}/\gamma$ is the real-valued aggregate that updates the global model sent back to the clients.
An input is valid if it lies in a bounded range and has a bounded norm. For public parameters $(d,k,B)$, namely the dimension $d$, the bit length $k$ of each coordinate, and the $\ell_2$ norm bound $B$, the validity predicate is
\begin{equation}
\mathsf{Valid}(\mathbf{x})=1 \iff \mathbf{x}\in[-2^{k-1},2^{k-1})^d \ \wedge\ \|\mathbf{x}\|_2\le B . \nonumber
\end{equation}
The range bound makes field arithmetic exact. The norm bound is the sensitivity on which DP is calibrated, and the standard defence that caps the influence of poisoned updates~\cite{bell2023acorn,rathee2023elsa,lycklama2023rofl}.
An honest client holds a valid input by construction. During quantisation, it clamps every coordinate of $\gamma\mathbf{u}_i$ to $[-2^{k-1},2^{k-1}-1]$ before rounding and conditions the randomised rounding on $\|\mathbf{x}_i\|_2\le B$~\cite{kairouz2021distributed}, with $B=\lceil\gamma C+\sqrt{d}\rceil$ to leave room for the rounding error.
Clamping can only decrease the norm, so the sensitivity remains $B$.
The scale $\gamma$ sets the resolution of the whole vector: $\gamma\mathbf{u}_i$ has $\ell_2$ norm at most $\gamma C$, so its coordinates have a root-mean-square magnitude of at most $\gamma C/\sqrt{d}$. The bit length $k$ sets the range of a single coordinate and is chosen large enough that the clamp rarely binds (Section~\ref{sec:eval}).

The ideal functionality $\mathcal{F}_{\sys}$ in Fig.~\ref{fig:func} captures the desired behaviour of a round. It collects all inputs, keeps the valid ones, adds three independent Skellam components, and releases the result.
It hands the adversary two of the three noise components. This models what a corrupted server learns in any protocol where noise is verified by replication (Theorem~\ref{thm:optimal}), and the DP analysis accounts for it.
The set $\mathcal{V}$ of accepted clients is public. Honest clients hold valid inputs and are always accepted, so $\mathcal{V}$ reveals only which corrupt clients misbehaved. A client that drops out ($\mathbf{x}_i=\bot$) is not in $\mathcal{V}$, which reveals only that its message did not arrive.

\begin{figure}[t]
\begin{tcolorbox}[colback=white,colframe=black!60,boxrule=0.5pt,left=4pt,right=4pt,top=3pt,bottom=3pt,title={Functionality $\mathcal{F}_{\sys}$($d,k,B,\sigma^2$)},fonttitle=\small\bfseries,coltitle=black,colbacktitle=black!8]
\footnotesize
\begin{enumerate}[leftmargin=*]\setlength\itemsep{0pt}
\item Receive $\mathbf{x}_i$ from every honest client $\Cli_i$, and $\mathbf{x}_i^*\in\mathbb{Z}^d\cup\{\bot\}$ from $\mathcal{A}$ for every corrupt $\Cli_i$.
\item Let $\mathcal{V}=\{i:\mathbf{x}_i\neq\bot\wedge\mathsf{Valid}(\mathbf{x}_i)=1\}$.
\item Sample $\boldsymbol{\eta}_0,\boldsymbol{\eta}_1,\boldsymbol{\eta}_2\overset{\$}{\leftarrow}\Sk(\sigma^2)^d$.
\item If $\Srv_{\theta^*}$ is corrupt, send $(\boldsymbol{\eta}_{\theta^*},\boldsymbol{\eta}_{\theta^*+1})$ to $\mathcal{A}$.
\item Compute $\mathbf{y}=\sum_{i\in\mathcal{V}}\mathbf{x}_i+\boldsymbol{\eta}_0+\boldsymbol{\eta}_1+\boldsymbol{\eta}_2$ and send $(\mathbf{y},\mathcal{V})$ to $\mathcal{A}$.
\item On $\mathsf{continue}$ from $\mathcal{A}$, output $(\mathbf{y},\mathcal{V})$ to all parties. On $\mathsf{abort}$, output $\bot$.
\end{enumerate}
\end{tcolorbox}
\vspace{-2mm}
\caption{Ideal functionality for one round of \sys.}
\label{fig:func}
\end{figure}

\subsection{Threat Model}
\label{sec:threat-model}

A static, probabilistic polynomial-time adversary $\mathcal{A}$ corrupts at most one server, denoted $\Srv_{\theta^*}$, and an arbitrary subset of clients.
Corrupted parties may deviate arbitrarily and collude.
This is the standard honest-majority setting of three-party computation~\cite{araki2016high,chida2018fast}. Models with non-colluding servers are also common in privacy-preserving machine learning services~\cite{wang2024trustmis,wang2022towards}.
Channels are authenticated and private.
Clients sign their submissions, so servers can resolve disputes about which message a client sent.
We target security with abort. The adversary can force a round to abort, but it cannot otherwise influence the result.

\subsection{Design Goals}
\label{sec:goals}

\sys{} aims at the following four goals.
\begin{itemize}[leftmargin=*,topsep=0pt]
\item G1 (input privacy): the adversary learns nothing about honest inputs beyond $\mathbf{y}$ and its own noise components.
\item G2 (robustness): the released $\mathbf{y}$ contains only valid inputs.
\item G3 (noise integrity): the noise in $\mathbf{y}$ is exactly $\boldsymbol{\eta}_0+\boldsymbol{\eta}_1+\boldsymbol{\eta}_2$ with fresh $\Sk(\sigma^2)$ components. In particular, it can neither be omitted nor biased.
\item G4 (efficiency): each client sends one message, the servers run a constant number of rounds, and the per-client communication among servers is $o(d)$.
\end{itemize}

\section{The \sys{} Protocol}
\label{sec:construction}

This section details the building blocks of Fig.~\ref{fig:overview}.
We describe replicated-PRF noise (Section~\ref{sec:noise}), the client encoding (Section~\ref{sec:encoding}), and the distributed FLPCP over RSS (Section~\ref{sec:flpcp}).
Section~\ref{sec:full} assembles the full protocol and analyses its complexity.

\subsection{Replicated-PRF Skellam Noise Integrity}
\label{sec:noise}

During setup, the servers sample three PRF keys $K_0,K_1,K_2$ and give $(K_\theta,K_{\theta+1})$ to $\Srv_\theta$, as for pseudorandom RSS.
In a session with identifier $\mathsf{sid}$, component $\theta\in\{0,1,2\}$ of the noise{, which we abbreviate as $\boldsymbol{\eta}_\theta=\sh{\boldsymbol{\eta}}_\theta$,} is
\begin{equation}
\boldsymbol{\eta}_\theta = \mathsf{SampleSk}\big(\sigma^2,\ \PRF_{K_\theta}(\texttt{noise}\,\|\,\mathsf{sid})\big)\in\mathbb{Z}^d .
\label{eq:noise}
\end{equation}
The identifier $\mathsf{sid}$ must never repeat, since reusing it would reproduce the same noise and the difference of two outputs would be noise-free. Every honest server therefore includes a round counter in $\mathsf{sid}$ and refuses a second execution with the same $\mathsf{sid}$. An aborted round is repeated, if at all, under a new $\mathsf{sid}$.
The fixed label $\texttt{noise}$ separates domains. Distinct labels ($\texttt{noise}$, $\texttt{coin}$, $\texttt{rho}$) for the different uses of a PRF key and of $H$ make their outputs independent.
$\mathsf{SampleSk}$ deterministically maps a seed to $d$ independent $\Sk(\sigma^2)$ samples, using two Poisson samples per coordinate.
Both holders of component $\theta$ compute the same $\boldsymbol{\eta}_\theta$, so $\sh{\boldsymbol{\eta}}$ is a valid replicated sharing of $\boldsymbol{\eta}=\boldsymbol{\eta}_0+\boldsymbol{\eta}_1+\boldsymbol{\eta}_2\sim\Sk(3\sigma^2)^d$, obtained without any communication.
The servers add $\sh{\boldsymbol{\eta}}$ to the shared aggregate and open the result with a verified opening.

Suppose that $\Srv_{\theta^*}$ is corrupt. Every component $\theta$ has two holders, so at least one of them is honest and uses the correct $\boldsymbol{\eta}_\theta$. Let $\mathbf{a}_\theta=\sum_{i\in\mathcal{V}}\sh{\mathbf{x}_i}_\theta$ be the correct aggregate component held by the honest holder.
In the final opening, the receiver $\Srv_{\theta+1}$, which misses component $\theta$, obtains a value claimed to be $\sh{\mathbf{y}}_\theta$ from one holder and the digest $H(\sh{\mathbf{y}}_\theta)$ from the other (Eq.~\eqref{eq:open}).
If $\Srv_{\theta^*}$ uses a modified noise component $\boldsymbol{\eta}'_\theta=\boldsymbol{\eta}_\theta+\boldsymbol{\Delta}$ with $\boldsymbol{\Delta}\neq\mathbf{0}$, its message is computed from $\mathbf{a}_\theta+\boldsymbol{\eta}'_\theta$, whereas the honest holder's message is computed from $\mathbf{a}_\theta+\boldsymbol{\eta}_\theta$.
The receiver detects the deviation, since $H\big(\mathbf{a}_\theta+\boldsymbol{\eta}_\theta+\boldsymbol{\Delta}\big)\neq H\big(\mathbf{a}_\theta+\boldsymbol{\eta}_\theta\big)$
unless a collision of $H$ is found.
Omitting the noise ($\boldsymbol{\Delta}=-\boldsymbol{\eta}_\theta$), shrinking it, and adding a bias are special cases of $\boldsymbol{\Delta}\neq\mathbf{0}$ and abort the round.
The noise check thus costs nothing beyond the opening that the aggregate needs anyway.

The corrupt server $\Srv_{\theta^*}$ knows $\boldsymbol{\eta}_{\theta^*}$ and $\boldsymbol{\eta}_{\theta^*+1}$, so only $\boldsymbol{\eta}_{\theta^*+2}\sim\Sk(\sigma^2)^d$ is hidden from it. The clients, which see only $\mathbf{y}$, face noise $\Sk(3\sigma^2)^d$.
Theorem~\ref{thm:optimal} shows that a factor $3$ between the total variance and the variance hidden from a corrupt server is unavoidable when noise is generated without communication and verified by replication.
\sys{} exposes this as a \emph{dual guarantee} (Theorem~\ref{thm:dp}).
In \emph{coalition-DP mode}, we calibrate $\sigma^2$ for the coalition. This gives $\varepsilon$ against the coalition and a much smaller $\varepsilon$ against the clients.
In \emph{output-DP mode}, we calibrate $3\sigma^2$ to the central-DP variance. This gives exactly central-DP utility and $\varepsilon$ against the clients, and still about $1.8\varepsilon$ against a malicious server (Theorem~\ref{thm:dual}).

\subsection{Client Encoding with \texorpdfstring{Radix-$\beta$}{Radix-beta} Digits}
\label{sec:encoding}

RSS hides the input but does not constrain it. To let the servers check validity on shares, the client encodes its input so that the range and norm bounds become low-degree polynomial constraints.
Unlike quantisation (Section~\ref{sec:model}), which maps a real-valued update to the integer vector $\mathbf{x}$ and loses precision, encoding only rewrites $\mathbf{x}$ losslessly and does not affect accuracy.
Let $\beta=2^w$ with $w\mid k$. We drop the client index $i$ and write $\mathbf{x}=(x_1,\cdots,x_d)$.
The client writes each shifted coordinate $x_j+2^{k-1}\in[0,2^k)$, $j\in[d]$, with $k/w$ base-$\beta$ digits $\delta_{j,0},\cdots,\delta_{j,k/w-1}$.
It writes the slack $s=B^2-\|\mathbf{x}\|_2^2\ge0$ with $\kappa_\beta=\lceil\lceil\log_2(B^2+1)\rceil/w\rceil$ digits $\delta'_0,\cdots,\delta'_{\kappa_\beta-1}$.
Let $\boldsymbol{\delta}\in[0,\beta)^{D}$, with $D=dk/w+\kappa_\beta$, be the concatenation of all digits.
Both $\mathbf{x}$ and $s$ are \emph{linear} functions of $\boldsymbol{\delta}$:
\begin{align}
x_{j}&=\textstyle\sum_{u<k/w}\beta^u\delta_{j,u}-2^{k-1},\quad j\in[d],  \label{eq:xlin} \\
s&=\textstyle\sum_{u<\kappa_\beta}\beta^u\delta'_u .   \label{eq:slin}
\end{align}
Validity then reduces to two statements:
\begin{align}
&q_\beta(\delta_g)=0\quad \forall g\in[D], \label{eq:range}  \\
&\|\mathbf{x}\|_2^2+s-B^2=0, \label{eq:norm}
\end{align}
where $q_\beta(z)=\prod_{a=0}^{\beta-1}(z-a)$.
We require $d\,2^{2k-2}+\beta^{\kappa_\beta}<p/4$, under which Eq.~\eqref{eq:norm} over $\F$ implies the same equation over $\mathbb{Z}$ once Eq.~\eqref{eq:range} holds.
A larger $w$ reduces the number of shared field elements by a factor $w$ at the cost of a higher-degree gadget.
The client evaluates $q_\beta$ with $\beta/2+1$ multiplications using $(z-a)(z-\beta+1+a)=t+a(\beta-1-a)$,
where $t=z^2-(\beta-1)z$.

\begin{example}\label{ex:encoding}
Consider a single coordinate ($d=1$) with $k=8$, $\beta=16$ ($w=4$), input $x_1=-50$, and norm bound $B=100$. The client shifts the value to $x_1+2^{k-1}=-50+128=78$ and writes $78=14+16\cdot4$, so its $k/w=2$ radix-$16$ digits are $\delta_{1,0}=14,\delta_{1,1}=4$, and Eq.~\eqref{eq:xlin} reconstructs $x_1=14+16\cdot4-128=-50$. The slack is $s=B^2-\|\mathbf{x}\|_2^2=100^2-50^2=7500$. Since $\lceil\log_2(B^2+1)\rceil=\lceil\log_2 10001\rceil=14$, it has $\kappa_{16}=\lceil 14/4\rceil=4$ digits, $7500=12+16\cdot4+16^2\cdot13+16^3\cdot1$, i.e., $\delta'_0=12,\delta'_1=4,\delta'_2=13,\delta'_3=1$, which Eq.~\eqref{eq:slin} maps back to $s$. Thus $\boldsymbol{\delta}=(14,4,12,4,13,1)$ with $D=dk/w+\kappa_\beta=2+4=6$. The client proves $q_{16}(\delta_g)=0$ for all six digits, where $q_{16}(z)=\prod_{a=0}^{15}(z-a)$. This holds since every digit lies in $\{0,\ldots,15\}$, whereas an invalid digit such as $20$ gives $q_{16}(20)\neq0$. The verifier then checks $x_1^2+s-B^2=50^2+7500-10000=0$. Validity thus reduces to two algebraic conditions: (i) every digit satisfies the range polynomial $q_{16}$, and (ii) the quadratic constraint $x_1^2+s-B^2=0$ holds. \end{example}

\subsection{Distributed FLPCP over Replicated Shares}
\label{sec:flpcp}

The servers must check the $D$ range constraints of Eq.~\eqref{eq:range} and the norm constraint of Eq.~\eqref{eq:norm} on the replicated shares of $\boldsymbol{\delta}$ without learning $\boldsymbol{\delta}$.
Checking each constraint on shares would need MPC multiplications for every digit, since $q_\beta$ has degree $\beta$, which is prohibitive for $D$ in the hundreds of thousands.
We therefore adapt the FLPCP approach to RSS in three steps.
(1)~The client compresses the $D$ range constraints into a single constraint with random weights.
(2)~It expresses this constraint and the norm constraint as sums of evaluations of two proof polynomials, and secret-shares these polynomials together with its input.
(3)~The servers check these sums and, at a jointly generated random point, check that the proof polynomials are correctly formed.
In step~(3), the servers compute only linear functions of their RSS components and evaluate $q_\beta$ only on a few values obtained by verified openings.

\textbf{Step 1: Compressing the range constraints.}
If some digit is out of range, then $\sum_{g\in[D]}\rho_g\,q_\beta(\delta_g)\neq0$ for random weights $\boldsymbol{\rho}=(\rho_1,\cdots,\rho_D)\in\F^{D}$ (see Example~\ref{ex:compress}), except with probability about $1/p$. It therefore suffices to check this single sum.
The client and the servers derive $\tau$ such weight vectors by Fiat--Shamir as
\begin{equation}
\boldsymbol{\rho}^{(j)}=(\rho^{(j)}_1,\cdots,\rho^{(j)}_D)=H(\texttt{rho}\,\|\,j\,\|\,\mathsf{sid}\,\|\,h_0,h_1,h_2),
\label{eq:rho}
\end{equation}
where $j\in[\tau]$ and $h_\theta=H(\sh{\mathbf{D}}_\theta)$ is the hash of component $\theta$ of the client's data vector $\mathbf{D}$ (in Step~2), and $H$ is used as an extendable-output function that yields $D$ field elements. The hashes $h_\theta$ are public, so the client and every server can compute $\boldsymbol{\rho}^{(j)}$.
The client needs the weights to build its proof, so they cannot be hidden from it. Instead, hashing the shares binds $\boldsymbol{\rho}$ to the digits, so the client cannot choose $\boldsymbol{\delta}$ after seeing $\boldsymbol{\rho}$.
A malicious client could still grind over $\boldsymbol{\rho}$ offline by trying many inputs. To make this infeasible, the client proves the constraint for each of the $\tau$ independent weight vectors $\boldsymbol{\rho}^{(1)},\cdots,\boldsymbol{\rho}^{(\tau)}$, and all $\tau$ proofs must pass. Below, $\boldsymbol{\rho}$ and $\rho_g$ denote any single $\boldsymbol{\rho}^{(j)}$ and its entry $\rho^{(j)}_g$.

\begin{example}\label{ex:compress}
In Example~\ref{ex:encoding}, suppose a malicious client replaces the first digit $14$ by $20$, giving $\boldsymbol{\delta}=(20,4,12,4,13,1)$. The five valid digits contribute $q_{16}(\delta_g)=0$, while $q_{16}(20)=20\cdot19\cdots5=20!/4!\neq0$ because the prime $p$ exceeds $20$ and divides none of the factors. The weighted sum collapses to $\sum_{g\in[6]}\rho_g\,q_{16}(\delta_g)=\rho_1\cdot\tfrac{20!}{4!}$, which is $0$ only if $\rho_1=0$, i.e., with probability exactly $1/p$. A wrap-around digit behaves the same way, since $q_{16}(p-1)=\prod_{a=0}^{15}(-1-a)=16!\neq0$. With several invalid digits, say $\delta_1=20$ and $\delta_2=17$, the sum is $\rho_1c_1+\rho_2c_2$ with $c_1=20!/4!\neq0$ and $c_2=17!\neq0$. The errors could cancel, but for every fixed $\rho_2$ one $\rho_1$ makes the sum vanish, so this again happens with probability $1/p$. %In general the sum is a nonzero linear polynomial in $\boldsymbol{\rho}$, so a single random $\boldsymbol{\rho}$ catches any out-of-range digit except with probability $1/p$.
\end{example}

\textbf{Step 2: Proof polynomials and submission.}
For the range constraint, the client arranges the $D$ digits row by row in an $N_1\times L_1$ matrix $\hat{\boldsymbol{\delta}}$ with $L_1=\lceil D/N_1\rceil$, padded with zeros (note that $q_\beta(0)=0$), and arranges $\boldsymbol{\rho}$ in the same way into $\hat{\boldsymbol{\rho}}$.
Let $\hat{\boldsymbol{\delta}}_t$ and $\hat{\boldsymbol{\rho}}_t$ denote row $t$, with entries $\hat\delta_{t,\ell}$ and $\hat\rho_{t,\ell}$.
Row $t$ is one call of the gadget $G_1(\hat{\boldsymbol{\rho}}_t,\hat{\boldsymbol{\delta}}_t)=\sum_{\ell=1}^{L_1}\hat\rho_{t,\ell}\,q_\beta(\hat\delta_{t,\ell})$, which has degree $\beta+1$.
For each column $\ell$, the client defines the wire polynomial $A_\ell$ of degree $N_1$ with $A_\ell(t)=\hat\delta_{t,\ell}$ for $t\in[N_1]$ and a uniformly random value $A_\ell(0)$.
It also defines the \emph{public} weight polynomial $W_\ell$ with $W_\ell(t)=\hat\rho_{t,\ell}$ for $t\in[N_1]$ and $W_\ell(0)=0${; the servers compute $W_\ell$ themselves}.
The proof polynomial is $P_1(X)=G_1\big(\mathbf{W}(X),\mathbf{A}(X)\big)=\sum_{\ell=1}^{L_1}W_\ell(X)\,q_\beta\big(A_\ell(X)\big)$, where $\mathbf{W}(X)=(W_1(X),\cdots,W_{L_1}(X))$ and $\mathbf{A}(X)=(A_1(X),\cdots,A_{L_1}(X))$,
with $\deg P_1=(\beta+1)N_1$.
For $t\in[N_1]$, $P_1(t)=G_1(\hat{\boldsymbol{\rho}}_t,\hat{\boldsymbol{\delta}}_t)$ is the output of the gadget on row $t$.
Hence, if Eq.~\eqref{eq:range} holds, then
\begin{equation}
\sum_{t\in[N_1]}P_1(t)=\sum_{g\in[D]}\rho_g\, q_\beta(\delta_g)=0 .
\end{equation}
With $\tau$ weight vectors, the client computes one proof polynomial $P_1^{(j)}$ for each $\boldsymbol{\rho}^{(j)}$, using its weight polynomials $W^{(j)}_\ell$.
All $P_1^{(j)}$ share the wire polynomials $A_\ell$. Hence the values $q_\beta(A_\ell(t))$ are computed once and reused, and only the weighting is repeated.

For the norm constraint, the client arranges $\mathbf{x}$ row by row in an $N_2\times L_2$ matrix $\hat{\mathbf{x}}$ with $L_2=\lceil d/N_2\rceil$, padded with zeros, with rows $\hat{\mathbf{x}}_t$ and entries $\hat x_{t,\ell}$, and defines wire polynomials $Z_\ell$ of degree $N_2$ with $Z_\ell(t)=\hat x_{t,\ell}$ for $t\in[N_2]$, each with a random value $Z_\ell(0)$.
The gadget is $G_2(\hat{\mathbf{x}}_t)=\sum_{\ell=1}^{L_2}\hat x_{t,\ell}^2$, and the proof polynomial is $P_2(X)=G_2\big(\mathbf{Z}(X)\big)=\sum_{\ell=1}^{L_2}Z_\ell(X)^2$ with $\mathbf{Z}(X)=(Z_1(X),\cdots,Z_{L_2}(X))$,
of degree $2N_2${, so that $\sum_{t\in[N_2]}P_2(t)=\|\mathbf{x}\|_2^2$. No weights are needed, since this is a single constraint}.
If Eq.~\eqref{eq:norm} holds, then $\sum_{t\in[N_2]}P_2(t)+s-B^2=0$.

The client secret-shares with RSS the data vector $\mathbf{D}=\big(\boldsymbol{\delta},A_1(0),\cdots,A_{L_1}(0),Z_1(0),\cdots,Z_{L_2}(0)\big)$ of length $D+L_1+L_2${, so that $\Srv_\theta$ holds $\sh{\mathbf{D}}=(\sh{\mathbf{D}}_\theta,\sh{\mathbf{D}}_{\theta+1})$}.
The other evaluations of the wire polynomials need not be sent. For $t\ge1$, $A_\ell(t)$ is a digit in $\boldsymbol{\delta}$, and $Z_\ell(t)$ is a linear function of $\boldsymbol{\delta}$ by Eq.~\eqref{eq:xlin}.
After deriving $\boldsymbol{\rho}$ from the hashes of these shares by Eq.~\eqref{eq:rho}, it secret-shares the proof vector $\mathbf{P}$ in the same way, which contains the values $P_1(0),\cdots,P_1(\deg P_1)$ for every $P_1^{(j)}$ and $P_2(0),\cdots,P_2(\deg P_2)$.

\textbf{Step 3: Verification on replicated shares.}
Each server first checks that the components it received match the signed hashes and derives $\boldsymbol{\rho}$ by Eq.~\eqref{eq:rho} (Section~\ref{sec:full}).
The servers then generate the challenge $r$, which must be unpredictable even to a client that colludes with a server. Otherwise, the client could craft a malformed proof polynomial that agrees with the correct one at $r$.
The challenge of client $\Cli_i$ is therefore the pseudorandom sharing $\sh{r_i}$ with components
\begin{equation}
\sh{r_i}_\theta=\PRF_{K_\theta}\big(\texttt{coin}\,\|\,\mathsf{sid}\,\|\,i\,\|\,h_0,h_1,h_2\,\|\,h'_0,h'_1,h'_2\big),
\label{eq:coin}
\end{equation}
where $h'_\theta=H(\sh{\mathbf{P}}_\theta)$ is the hash of component $\theta$ of the proof vector.
Every server knows the PRF keys of only two components{, so no single server can predict $r_i$}.
The servers open $\sh{r_i}$ with a verified opening after the submission is fixed{, and re-derive it deterministically if $r_i\in\{0,\cdots,\max(\deg P_1,\deg P_2)\}$. We write $r$ for $r_i$ below}.

Let $\Lambda^{(m)}_t(r)$ denote the Lagrange basis polynomials over the nodes $\{0,\cdots,m\}$, evaluated at $r$.
All of the following values are linear in the shared vectors, with public coefficients:
\begin{align}
A_\ell(r)&=\sum_{t=0}^{N_1}\Lambda^{(N_1)}_t(r)\,A_\ell(t), \label{eq:qA}\\
Z_\ell(r)&=\sum_{t=0}^{N_2}\Lambda^{(N_2)}_t(r)\,Z_\ell(t), \label{eq:qX}\\
P_b(r)&=\sum_{t=0}^{\deg P_b}\Lambda^{(\deg P_b)}_t(r)\,P_b(t),\quad b\in\{1,2\}, \label{eq:qP}\\
\Sigma_1&=\sum_{t\in[N_1]}P_1(t), \label{eq:qS1}\\
\Sigma_2&=\sum_{t\in[N_2]}P_2(t)+s-B^2 . \label{eq:qS2}
\end{align}
Hence component $\theta$ of each value is the same linear function of $(\sh{\mathbf{D}}_\theta,\sh{\mathbf{P}}_\theta)$, with any public constant (e.g., $-B^2$ in $\Sigma_2$) added only to component~$0$, and server $\Srv_\theta$ computes both of its components of every value without communication.
With $\tau$ repetitions, Eqs.~\eqref{eq:qP} and~\eqref{eq:qS1} are evaluated for every $P_1^{(j)}$.
The servers then open the $L_1+L_2+2\tau+2$ values with a single batched verified opening.
They accept the client if and only if
\begin{align}
&\Sigma_1=\Sigma_2=0, \label{eq:decide}\\
&P_1(r)=\sum_{\ell}W_\ell(r)\,q_\beta\big(A_\ell(r)\big), \label{eq:decide1}\\
&P_2(r)=\sum_\ell Z_\ell(r)^2 . \label{eq:decide2}
\end{align}
With $\tau$ repetitions, the conditions on $\Sigma_1$ and Eq.~\eqref{eq:decide1} are checked for every $j\in[\tau]$, with $P_1^{(j)}$ and $W^{(j)}_\ell$.

Eq.~\eqref{eq:decide} is the \emph{sum check}, which certifies validity if the proof polynomials are correctly formed.
Eqs.~\eqref{eq:decide1} and~\eqref{eq:decide2} form the \emph{consistency check}, which ensures that they are. Without it, a client could submit an arbitrary polynomial whose sum is zero.
The consistency check evaluates the gadgets on the $L_1+L_2$ opened values, so the non-linear $q_\beta$ is never computed on shares.
By the Schwartz--Zippel lemma, a malformed $P_b$ passes it with probability at most $\deg P_b/(p-\max\deg-1)$.
The restriction on $r$ ensures that the opened $A_\ell(r)$ and $Z_\ell(r)$ are not entries of the input. Because of the random values $A_\ell(0)$ and $Z_\ell(0)$, they are uniform and leak nothing.

Every component is held by two servers, and the verified opening compares the two copies, so a malicious server cannot misreport an opened value. In the original FLPCP setting, by contrast, each verifier reports its own share, and a single dishonest verifier can make an invalid input pass.
All servers obtain identical opened values and reach the same decision.

\subsection{Putting Things Together}
\label{sec:full}

The replicated-PRF noise (Section~\ref{sec:noise}) addresses Gap~1 (C1). It makes the DP noise verifiable without communication, while one noise component stays hidden from each server.
The encoding and the distributed FLPCP (Sections~\ref{sec:encoding} and~\ref{sec:flpcp}) address Gap~2 (C2 and C3). The encoding turns the validity predicate into low-degree constraints that are linear in the shared digits, and the FLPCP checks them with local linear queries and a jointly generated challenge. A single client message thus suffices, and a server that colludes with the client cannot bypass the check.

Fig.~\ref{fig:protocol} specifies \sys{}. In a one-time setup, the servers sample the three PRF keys $\{K_0,K_1,K_2\}$, which later yield both the joint challenges and the noise. The client runs Steps 1 and 2 of Section~\ref{sec:flpcp} in a single message. The servers run Step 3, which consists of a check, a challenge, and a validation, followed by the aggregation of Section~\ref{sec:noise}.

Client $\Cli_i$ acts only once. It encodes its input into digits and shares the resulting data vector, with two components sent as short seeds and only the third sent explicitly.
It then derives the weights $\boldsymbol{\rho}$ from the hashes of its data shares (Eq.~\eqref{eq:rho}), computes the proof polynomials, and shares the proof vector in the same way.
Finally, it sends each component to its two holders and a signed list of all component hashes to every server, after which it may go offline.

In the check, every server expands the components it holds and compares them with the signed hashes. The servers report the clients whose components do not match along with their challenge messages, which do not depend on these lists, so the check adds no communication round.
Inconsistent clients are rejected, and a server that cannot exhibit a client-signed message supporting a claimed inconsistency is treated as misbehaving.
A malicious client may also \emph{equivocate}, i.e., sign different hash lists for different servers. The servers would then derive different weights and challenge components for it, and the verified opening of the challenges would fail.
To keep a client from aborting a round in this way, every server adds a digest of all hash lists it received to its challenge message. If the three digests agree, which is always the case for honest clients, nothing else happens.
Otherwise, the servers spend one additional round exchanging the client-signed hash lists and per-client digests of their challenge messages. A client with two different validly signed lists has provably equivocated and is rejected, and the challenges of the remaining clients are verified against the per-client digests.
A submission that reached only some of the servers is completed in the same round. Every component has two holders and is covered by the signed hash list, so the other holder forwards it, and the client is rejected only if some component remains missing.
Signatures cannot be forged, so a corrupt server cannot frame an honest client.
In the challenge, the servers derive $r_i$ for each submitted client from the PRF keys (Eq.~\eqref{eq:coin}) and open all challenges with one batched verified opening. Since $r_i$ is fixed only after the submission, the client cannot adapt its proof to it.
In the validation, each server evaluates the linear queries of Eqs.~\eqref{eq:qA}--\eqref{eq:qS2} on its two components. The servers open the results with one batched verified opening, apply the decision rule of Eqs.~\eqref{eq:decide}--\eqref{eq:decide2}, and let the accepted clients form $\mathcal{V}$.
In the aggregation, each server sums the accepted inputs on its components, adds the PRF-derived noise components of Eq.~\eqref{eq:noise}, and opens the noisy aggregate $\sh{\mathbf{y}}$.
Any hash mismatch in a verified opening aborts the round. A corrupt server can thus stop the protocol but cannot change the challenges, the accept decisions, the aggregate, or the noise.
Clients alone cannot stop it. If all servers are honest, every deviation of a client leads to its rejection and the round completes.

\begin{figure}[t]
\begin{tcolorbox}[colback=white,colframe=black!60,boxrule=0.5pt,left=4pt,right=4pt,top=3pt,bottom=3pt,title={Protocol $\Pi_{\sys{}}$},fonttitle=\small\bfseries,coltitle=black,colbacktitle=black!8]
\footnotesize
\begin{tcolorbox}[protoblock,colback=partorange!12]
\textbf{Setup.} $K_0,K_1,K_2\leftarrow\{0,1\}^\lambda$. Server $\Srv_\theta$ gets $(K_\theta,K_{\theta+1})$.
\end{tcolorbox}
\begin{tcolorbox}[protoblock,colback=figblue!12]
\textbf{Client $\Cli_i$ (one message).}

\textbf{Encoding.} Encode $\mathbf{x}\rightarrow\boldsymbol{\delta}$ (Section~\ref{sec:encoding}).

\textbf{Step 1: Compressing the range constraints.}
\begin{enumerate}[label=\arabic*),leftmargin=*]\setlength\itemsep{0pt}
\item Pick pads $A_\ell(0),Z_\ell(0)\overset{\$}{\leftarrow}\F$. Share the data vector $\mathbf{D}=\big(\boldsymbol{\delta},\allowbreak A_1(0),\cdots,A_{L_1}(0),\allowbreak Z_1(0),\cdots,Z_{L_2}(0)\big)$ and let $h_\theta=H(\sh{\mathbf{D}}_\theta)$.
\item Derive $\boldsymbol{\rho}^{(1)},\cdots,\boldsymbol{\rho}^{(\tau)}$ from $h_0,h_1,h_2$ by Eq.~\eqref{eq:rho}.
\end{enumerate}
\textbf{Step 2: Proof polynomials and submission.}
\begin{enumerate}[label=\arabic*),leftmargin=*]\setlength\itemsep{0pt}
\item Compute the proof polynomials $P_1^{(1)},\cdots,P_1^{(\tau)},P_2$ and form the proof vector
\[
\mathbf{P}=\big(\{P_1^{(j)}(t)\}_{j\in[\tau],\,0\le t\le\deg P_1},\ \{P_2(t)\}_{0\le t\le\deg P_2}\big).
\]
\item Share $\mathbf{P}$ and let $h'_\theta=H(\sh{\mathbf{P}}_\theta)$.
\item Send $(\sh{\mathbf{D}}_\theta,\sh{\mathbf{P}}_\theta)$ to $\Srv_\theta$ and $\Srv_{\theta-1}$. Send $(h_\theta,h'_\theta)_\theta$ to all servers.
\end{enumerate}
\end{tcolorbox}
\begin{tcolorbox}[protoblock,colback=nored!8]
\textbf{Servers.}

\textbf{Step 3: Verification on replicated shares.}
\begin{enumerate}[label=\arabic*),leftmargin=*]\setlength\itemsep{0pt}
\item \textbf{Check.} Expand the held components and compare them with $h_0,h_1,h_2,h'_0,h'_1,h'_2$. Report the clients whose components do not match to the other servers. Send a digest of all received hash lists with the challenge message. If the digests differ, exchange the signed lists and reject every client with two different signed lists. Derive $\boldsymbol{\rho}^{(1)},\cdots,\boldsymbol{\rho}^{(\tau)}$ from $h_0,h_1,h_2$ by Eq.~\eqref{eq:rho}.
\item \textbf{Challenge.} For each submitted client, compute the held components of $\sh{r_i}$ by Eq.~\eqref{eq:coin} and open $r_i$ with a verified opening. Re-derive $r_i$ if $r_i\le\max\deg$.
\item \textbf{Validation.} For each client not rejected in the check, compute Eqs.~\eqref{eq:qA}--\eqref{eq:qS2} on the held components and open them with a verified opening. Accept the client if and only if Eqs.~\eqref{eq:decide}--\eqref{eq:decide2} hold. Let $\mathcal{V}$ be the set of accepted clients.
\end{enumerate}
\textbf{Aggregation} (Section~\ref{sec:noise}).
\begin{enumerate}[label=\arabic*),leftmargin=*]\setlength\itemsep{0pt}
\item For each held $\theta$, compute $\sh{\mathbf{y}}_\theta=\sum_{i\in\mathcal{V}}\sh{\mathbf{x}_i}_\theta+\boldsymbol{\eta}_\theta$ with $\boldsymbol{\eta}_\theta$ from Eq.~\eqref{eq:noise}.
\item Open $\sh{\mathbf{y}}$ with a verified opening and output $(\mathbf{y},\mathcal{V})$.
\end{enumerate}
Any hash mismatch in a verified opening $\Rightarrow$ abort.
\end{tcolorbox}
\end{tcolorbox}
\vspace{-2mm}
\caption{The \sys{} protocol.}
\label{fig:protocol}
\end{figure}

Table~\ref{tab:complexity} summarises the costs.
Choosing $N_1\approx\sqrt{D/(\beta+1)}$ balances the $L_1$ opened values against the proof length $(\beta+1)N_1$, and $N_2\approx\sqrt{d/2}$ balances $L_2$ against $2N_2$.
The proof size and the number of opened elements per client are then both $O\big(\sqrt{\beta D}+\sqrt{d}\big)=O\big(\sqrt{dk\beta/w}\big)$ since $D=dk/w+\kappa_\beta$, so per-client server communication is sublinear in $d$.
Generic honest-majority 3PC~\cite{chida2018fast} needs about $3dk+2d$ field elements for the same predicate.
The client upload is dominated by the explicit component $\sh{\mathbf{D}}_2$, sent to its two holders, i.e., $2(dk/w+\kappa_\beta)$.
The servers run a constant number of rounds (three openings, plus one round if a client equivocates), independent of $n$ and $d$.

\begin{table}[t]
\centering
\caption{Theoretical costs per client and round. $\Omega$: asymptotic lower bound.
}
\vspace{-2mm}
\label{tab:complexity}
\setlength{\tabcolsep}{3pt}
\renewcommand{\arraystretch}{1.0}
\begin{tabular}{lcc}
\toprule
 & \sys{} & Generic 3PC~\cite{chida2018fast} \\
\midrule
Client upload & $2(D+O(\sqrt{\beta D}))$ & $2D$ \\
Client compute & $O(\beta N_1 D)$ & $O(D)$ \\
Server compute & $O(D+\beta N_1+N_2)$ & $O(D)$ \\
Server comm.\  & $L_1+L_2+2\tau+3$ & $  3D+2d$ \\
Server rounds & $3$ & $\ge 5$ \\
Noise comm.\ & $0$ & $\Omega(d\,\sigma^2)$ \\
\bottomrule
\end{tabular}
\end{table}

\section{Security Analysis}
\label{sec:security}

Throughout this section, $\mathcal{A}$ corrupts the server $\Srv_{\theta^*}$ and the clients in $\mathcal{I}^*\subseteq[n]$.
$H$ is a random oracle for the Fiat--Shamir weights and is collision resistant.
$\PRF$ is a secure pseudorandom function, and $\mathsf{PRG}$ and $\mathsf{SampleSk}$ are instantiated from it.
We also assume that $\mathsf{SampleSk}$ is an \emph{exact} sampler. On a uniform seed, its output is distributed exactly as $\Sk(\sigma^2)^d$.
We give proof sketches. They follow standard hybrid arguments.

\begin{lemma}[Verified opening]
\label{lem:open}
Let $\sh{x}$ be a replicated sharing in which every honest server holds the correct copies of its components.
Then, except with probability $\negl(\lambda)$, every honest server either outputs $x$ or aborts, regardless of the behaviour of $\Srv_{\theta^*}$.
\end{lemma}
\begin{proof}[{Proof sketch}]
An honest receiver $\Srv_\theta$ misses one component $\sh{x}_{\theta+2}$. It gets $\sh{x}_{\theta+2}$ from one holder and $H(\sh{x}_{\theta+2})$ from the other.
At most one of the two holders is corrupt.
A wrong value from the sender is caught by the honest hasher unless $H$ has a collision.
A wrong hash from the hasher contradicts the honest sender and causes an abort.
\end{proof}

Every opened value in \sys{} is a linear function of components that honest servers hold correctly.
Hence a corrupt server can influence an opened value only by aborting.

\begin{lemma}[Honest-prover zero knowledge]
\label{lem:zk}
For an honest client, the values opened in the validation are distributed as
\begin{equation}
\big(\mathbf{A}(r),\mathbf{Z}(r),{(G_1(\mathbf{W}^{(j)}(r),\mathbf{A}(r)))_{j\in[\tau]}},G_2(\mathbf{Z}(r)),{\mathbf{0}_{\tau}},0\big),
\end{equation}
where $\mathbf{A}(r)\in\F^{L_1}$ and $\mathbf{Z}(r)\in\F^{L_2}$ are uniform and independent of the client's input.
\end{lemma}
\begin{proof}[{Proof sketch}]
For $r\notin\{0,\cdots,\max\deg\}$, the Lagrange coefficient of the pad $A_\ell(0)$ in $A_\ell(r)$ is nonzero.
The pads are uniform and independent, so $\mathbf{A}(r)$ is uniform. The same holds for $\mathbf{Z}(r)$.
For an honest prover, the remaining opened values are public functions of these values, and all sums $\Sigma$ are $0$.
\end{proof}

\begin{lemma}[Soundness]
\label{lem:sound}
Let $\Cli_i$ be corrupt, possibly colluding with $\Srv_{\theta^*}$, and suppose that its consistent shared digits $\boldsymbol{\delta}^*$ do not encode a valid input.
Then $\Cli_i$ is accepted with probability at most
\begin{equation}
\xi_{\mathsf{snd}}=\frac{{\tau}(\beta+1)N_1+2N_2}{p-\max\deg-1}+\frac{q_H+1}{p^{\tau}}+\negl(\lambda),
\label{eq:snd}
\end{equation}
where $q_H$ is the number of random-oracle queries of $\mathcal{A}$.
\end{lemma}
\begin{proof}[{Proof sketch}]
By Lemma~\ref{lem:open}, the opened values are the true linear queries, or the round aborts.
The challenge $r=\sum_\theta\PRF_{K_\theta}(\mathsf{tag})$ depends on $K_{\theta^*+2}$, which $\mathcal{A}$ does not know.
Since $\mathsf{tag}$ fixes the submission, $r$ is uniform and independent of it, up to the PRF advantage.
Let $P_1^{*(j)}$ and $P_2^*$ be the submitted proof polynomials, and let
\begin{align}
Q^{(j)}_1(X)&=P_1^{*(j)}(X)-G_1\big(\mathbf{W}^{(j)}(X),\mathbf{A}(X)\big),\nonumber\\
Q_2(X)&=P_2^*(X)-G_2\big(\mathbf{Z}(X)\big)
\end{align}
measure how far they are from correctly formed ones. We distinguish three cases.

\textit{Case~1: a malformed proof polynomial}, i.e., some $Q^{(j)}_1\not\equiv0$ or $Q_2\not\equiv0$.
A nonzero polynomial vanishes at the uniform $r$ with probability at most its degree divided by the number $p-\max\deg-1$ of admissible values of $r$ (Schwartz--Zippel lemma).
The degrees are at most $(\beta+1)N_1$ for each of the $\tau$ polynomials $Q^{(j)}_1$ and $2N_2$ for $Q_2$, so a union bound gives the first term.

\textit{Case~2: well-formed proof polynomials but an out-of-range digit.}
Then $\Sigma^{(j)}_1=\sum_g\rho^{(j)}_g\,q_\beta(\delta^*_g)$ for every $j$.
The weights are a random-oracle output that binds $\boldsymbol{\delta}^*$. Each query therefore yields fresh weights, and all $\tau$ sums vanish with probability $p^{-\tau}$ (Example~\ref{ex:compress}). Over at most $q_H+1$ queries, this gives the second term.

\textit{Case~3: all digits in range but $\|\mathbf{x}^*\|_2>B$.}
Then $\big|\|\mathbf{x}^*\|^2_2+s^*-B^2\big|<p/2$, so $\Sigma_2$ cannot wrap around modulo $p$. Hence $\Sigma_2=0$ over $\F$ implies $\|\mathbf{x}^*\|^2_2\le B^2$ over the integers, and the client is always rejected.

The term $\negl(\lambda)$ covers breaking the PRF or finding a collision of $H$.
\end{proof}

For our parameters ($p=2^{61}-1$, $d\le2^{16}$, and $\tau=2$), the first term of Eq.~\eqref{eq:snd} is below $2^{-49}$, and it is below $2^{-48}$ at the dimensions and bit lengths of our FL models. It allows no grinding, because $r$ is generated after submission.
The second term reflects offline grinding over $\boldsymbol{\rho}$. For $q_H=2^{40}$, it is about $2^{-21}$ with $\tau=1$, which is too weak, and about $2^{-82}$ with $\tau=2$, as in the multi-proof mode of Prio3~\cite{vdaf}.
Only $P_1$ is repeated. For $d\in[2^{14},2^{16}]$ and $w\in\{1,4\}$, $\tau=2$ adds $(\beta+1)N_1+1$ elements to the proof vector and $2$ opened values. This increases the client upload by at most $2.2\%$ and the validation traffic by at most $0.25\%$, both attained at $d=2^{14}$.\footnote{The client upload is $2(|\mathbf{D}|+|\mathbf{P}|)$ with $|\mathbf{D}|=D+L_1+L_2$ and $|\mathbf{P}|=\tau\big((\beta+1)N_1+1\big)+2N_2+1$, and the validation traffic is $L_1+L_2+2\tau+3$ elements. Going from $\tau=1$ to $\tau=2$ thus increases them by the fractions $\big((\beta+1)N_1+1\big)/\big(D+L_1+L_2+(\beta+1)N_1+2N_2+2\big)$ and $2/(L_1+L_2+5)$. At $d=2^{14}$, these are $749/34633\approx2.2\%$ for $w=4$ and $2/814\approx0.25\%$ for $w=1$.}

\begin{theorem}[Security]
\label{thm:security}
$\Pi_{\sys{}}$ securely computes $\mathcal{F}_{\sys}$ with abort in the random-oracle model against a static malicious adversary corrupting at most one server and any subset of clients.
The statistical error is $n\,\xi_{\mathsf{snd}}$, plus the advantage against the PRF and against the collision resistance of $H$.
\end{theorem}
\begin{proof}[{Proof sketch}]
The simulator plays the honest parties and proceeds through the following hybrids.
\begin{enumerate}[leftmargin=*]
\item[$\mathsf{H}_1$:] Replace $\PRF_{K_{\theta^*+2}}$ by a random function (PRF security).
\item[$\mathsf{H}_2$:] Replace the components of honest clients seen by $\Srv_{\theta^*}$ by random values (one-time pad and PRG security).
\item[$\mathsf{H}_3$:] Simulate the values opened for honest clients with Lemma~\ref{lem:zk}.
\item[$\mathsf{H}_4$:] Extract each corrupt input $\mathbf{x}^*_i$ from the components of honest servers, and accept it iff $\mathsf{Valid}(\mathbf{x}^*_i)$ (Lemma~\ref{lem:sound}).
\item[$\mathsf{H}_5$:] Sample the noise ideally, and derive the last opened output component from $\mathbf{y}=\sum_{i\in\mathcal{V}}\mathbf{x}_i+\sum_\theta\boldsymbol{\eta}_\theta$.
\item[$\mathsf{H}_6$:] Abort whenever $\Srv_{\theta^*}$ sends a wrong value or hash (Lemma~\ref{lem:open}).
\end{enumerate}
$\mathsf{H}_6$ depends on honest inputs only through $(\mathbf{y},\mathcal{V})$, and on the noise only through $(\boldsymbol{\eta}_{\theta^*},\boldsymbol{\eta}_{\theta^*+1},\mathbf{y})$. This is exactly what $\mathcal{F}_{\sys}$ provides.
\end{proof}

\begin{theorem}[Differential privacy]
\label{thm:dp}
Consider zero-out neighbouring sets of honest inputs, i.e., the valid input of one honest client is replaced by $\mathbf{0}$.
Conditioned on not aborting, a round of \sys{} with per-component variance $\sigma^2$ is
\begin{itemize}
\item $(\alpha,\varepsilon_{\Sk}(\alpha,\sigma^2))$-RDP with respect to the view of $\mathcal{A}$ corrupting one server and any set of clients (\emph{coalition DP}), and
\item $(\alpha,\varepsilon_{\Sk}(\alpha,3\sigma^2))$-RDP with respect to the released $(\mathbf{y},\mathcal{V})$ (\emph{output DP}),
\end{itemize}
with $\Delta_2=B$ and $\Delta_1=\min(B^2,\sqrt{d}B)$ in Lemma~\ref{lem:skellam}, up to a negligible additive term from the PRF (computational DP~\cite{mironov2009computational}).
Over $T$ rounds, including aborted ones, the guarantees compose additively.
\end{theorem}
\begin{proof}[{Proof sketch}]
By Theorem~\ref{thm:security}, the view of $\mathcal{A}$ is a function of $(\mathbf{y},\mathcal{V},\boldsymbol{\eta}_{\theta^*},\boldsymbol{\eta}_{\theta^*+1})$ and the corrupt inputs.
Given the corrupt inputs, this is equivalent to knowing
\begin{equation}
\mathbf{z}=\sum_{i\in\mathcal{V}\setminus\mathcal{I}^*}\mathbf{x}_i+\boldsymbol{\eta}_{\theta^*+2}, \qquad \boldsymbol{\eta}_{\theta^*+2}\sim\Sk(\sigma^2)^d .
\end{equation}
Honest clients are always accepted and $\mathbf{0}$ is valid, so $\mathcal{V}$ is the same in both worlds.
The sum changes by at most $B$ in $\ell_2$ norm and $\min(B^2,\sqrt dB)$ in $\ell_1$ norm. Lemma~\ref{lem:skellam} gives coalition DP.
Clients see only $(\mathbf{y},\mathcal{V})$, whose noise is $\sum_\theta\boldsymbol{\eta}_\theta\sim\Sk(3\sigma^2)^d$. This gives output DP.
Selective abort is post-processing, and every round uses a fresh $\mathsf{sid}$ and hence fresh noise.
\end{proof}

\begin{theorem}[Optimality of the $3\times$ overhead]
\label{thm:optimal}
Consider any three-server protocol in which the noise is $\boldsymbol{\eta}=\sum_{c}\mathbf{f}_c$ with independent components.
Suppose that each component $\mathbf{f}_c$ is computed without communication by a set $\mathcal{H}_c$ of at least two servers, as required for its correctness to be verified by replication against one malicious server.
Let $V_\theta$ be the variance of the part of $\boldsymbol{\eta}$ unknown to $\Srv_\theta$.
Then $\min_\theta V_\theta\le \mathrm{Var}(\boldsymbol{\eta})/3$.
\end{theorem}
\begin{proof}
The part unknown to $\Srv_\theta$ is $\sum_{c:\,\theta\notin\mathcal{H}_c}\mathbf{f}_c$. By independence,
\begin{equation}
\sum_{\theta}V_\theta=\sum_c \mathrm{Var}(\mathbf{f}_c)\,\big(3-|\mathcal{H}_c|\big)\le\mathrm{Var}(\boldsymbol{\eta}).
\end{equation}
The minimum is at most the average.
\end{proof}

\sys{} attains this bound with equality.
Beating it requires interaction whose cost grows with the noise~\cite{dwork2006our,wei2023securely}, or trusting a single noise generator.

\begin{theorem}[Dual guarantee at central utility]
\label{thm:dual}
Set the per-component variance to $\sigma_{\mathsf{c}}^2/3$, where $\sigma_{\mathsf{c}}^2$ is the variance of the central Skellam mechanism for a target $(\varepsilon,\delta)$.
This gives central utility and $(\varepsilon,\delta)$-DP against the clients.
Against the coalition, it gives $(\varepsilon',\delta)$-DP for a single release, with $\varepsilon'\in[1.8\varepsilon,1.9\varepsilon]$ for $\delta=10^{-5}$ and $\varepsilon\in[0.5,4]$.
\end{theorem}
\begin{proof}[{Proof sketch}]
The released output contains all three components, whose variances sum to $\sigma_{\mathsf{c}}^2$, so the output guarantee follows from Theorem~\ref{thm:dp}.
The coalition misses only one component, of variance $\sigma_{\mathsf{c}}^2/3$.
Ignoring the lower-order term of Lemma~\ref{lem:skellam}, the RDP is $\alpha\zeta$ with $\zeta=\Delta_2^2/(2\sigma^2)$, so dividing the variance by $3$ multiplies $\zeta$ by $3$.
Minimising the conversion of~\cite{canonne2020discrete} over $\alpha$ gives approximately $\varepsilon(\zeta)=\zeta+2\sqrt{\zeta\log(1/\delta)}$.
The square-root term dominates for small $\zeta$ and grows by $\sqrt{3}$, and the linear term dominates for large $\zeta$ and grows by $3$. Hence $\varepsilon'/\varepsilon$ lies between about $\sqrt{3}$ and $3$.
Numerical minimisation over $\alpha$ with $\delta=10^{-5}$ gives $\varepsilon'/\varepsilon=1.81$, $1.82$, $1.85$, and $1.89$ for $\varepsilon=0.5$, $1$, $2$, and $4$.
\end{proof}

\section{Implementation and Evaluation}
\label{sec:eval}

\subsection{Setup}
\label{sec:setup}

\textbf{Implementation.}
\sys{} is implemented in Python~3.9 with vectorised arithmetic over $p=2^{61}-1$, SHAKE-256 as the PRF and PRG, and SHA-256 as $H$. $\mathsf{SampleSk}$ uses the NumPy Poisson sampler seeded with the PRF output.
The three servers run as single-core processes on one machine, connected by TCP. A transport-layer shaper emulates a LAN (1\,Gbps, 0.2\,ms RTT) and a WAN (100\,Mbps, 80\,ms RTT) on every directed link, delaying each message by its transmission time at the link rate plus the one-way latency.
Experiments ran on a 24-core Linux server with 125\,GB RAM, and FL local training used an RTX~4090 GPU.

\textbf{Parameters.}
Unless stated otherwise, $k=8$, $B=2^{k-1}\sqrt{d}/2$, $N_1=\lceil\sqrt{D/(\beta+1)}\rfloor$, $N_2=\lceil\sqrt{d/2}\rfloor$, and $w\in\{1,2,4\}$ ($\beta\in\{2,4,16\}$).
All measurements use two weight vectors ($\tau=2$, Section~\ref{sec:security}). Timing complete submissions and server rounds also with $\tau=1$ isolates the second range proof. For $d\in\{2^{14},2^{16}\}$, it adds $18$--$28\%$ ($w=4$) and $34$--$44\%$ ($w=1$) client time, and $16$--$20\%$ and $28$--$33\%$ server computation. This stays well below $2\times$ because the wire polynomials and the values $q_\beta(A_\ell(t))$ are computed once and reused.
DP uses $\delta=10^{-5}$ and zero-out neighbouring.

\textbf{Baselines.}
\emph{Plain} aggregates replicated shares with per-server noise and no validation or verification, a lower bound on cost.
\emph{Generic 3PC} evaluates the same validity predicate with the maliciously secure honest-majority protocol of Chida et al.~\cite{chida2018fast}, both in Python on our field arithmetic and transport and in MP-SPDZ~\cite{keller2020mp}, which runs on localhost with data/bandwidth plus rounds$\times$RTT added as network cost.
No baseline generates verifiable noise, since sampling it inside MPC needs $\Theta(\sigma^2)$ shared random bits per coordinate (about $4.4\times10^{14}$ per round at the FEMNIST scale).
Timings are medians over three runs, except for Generic~3PC in Python at the FL dimensions (one run).

\textbf{FL benchmarks.}
Following~\cite{agarwal2021skellam,kairouz2021distributed,lycklama2023rofl}, we use two benchmarks with non-IID clients, the typical setting of FL~\cite{chen2023fedcml}.
\emph{Federated EMNIST} (FEMNIST) has $3{,}400$ naturally non-IID clients, each holding the characters of one writer ($62$ classes). We train a CNN from scratch with two $3\times3$ convolutions ($32/64$ channels), max-pooling, and a $32$-unit dense layer ($d=121{,}246$).
\emph{CIFAR-10} is split over $5{,}000$ clients with a Dirichlet($0.5$) label distribution, and the $4{,}761$ clients with at least four samples participate. Since DP training benefits from good features~\cite{tramer2021differentially}, clients fine-tune a two-layer MLP head ($512{\to}256{\to}10$, $d=133{,}898$) on frozen ImageNet ResNet-18~\cite{he2016deep} features.
Each client is sampled in a round with probability $q_{\mathsf{s}}\approx0.15$ and $0.21$, respectively, i.e., $n_{\mathsf{s}}=500$ and $1{,}000$ clients per round in expectation. For simplicity, the training simulation draws exactly $n_{\mathsf{s}}$ clients per round. A sampled client runs $5$ local SGD steps with learning rate $0.1$, clips its update to $C=0.5$, and quantises it with scale $\gamma=32\sqrt d/C$, so the scaled update has $\ell_2$ norm at most $\gamma C=32\sqrt d$, i.e., about $32$ quantisation steps per coordinate in root mean square.
We set $k=16$, so that $2^{k-1}>B$, the norm bound implies the range bound, and no coordinate is ever clamped.
A large $k$ is needed because model updates are heavy-tailed. The largest scaled coordinate in a round is on average $92$ (FEMNIST) and $68$ (CIFAR-10) times the root-mean-square coordinate.
With the default $k=8$, nearly every client would have clamped coordinates, and the clamp would remove $19\%$ and $16\%$ of the update energy. In a control run with this clamp ($\varepsilon=4$, output-DP mode, one seed), accuracy drops from $77.5\%$ to $74.6\%$ on FEMNIST and from $85.1\%$ to $84.9\%$ on CIFAR-10.
With $k=12$, the clamp touches fewer than $3\times10^{-7}$ of the coordinates and leaves both accuracies unchanged, so $k=12$ is a cheaper alternative. The server applies FedAvg with learning rate $1$ and momentum $0.5$ for $T=200$ rounds.
Clients sample themselves with private coins, and an unsampled client submits the all-zero vector with a valid proof. The servers thus cannot tell who was sampled, so amplification by subsampling also holds against the coalition, at the price of $1/q_{\mathsf{s}}$ times more server work.
Privacy is accounted at the client level at $\delta=10^{-5}$, approximating every Skellam component by a Gaussian of the same variance and using the RDP of the subsampled Gaussian mechanism. Without subsampling, the two RDP curves differ by a relative factor below $10^{-7}$ at our noise scales ($\sigma^2>10^{8}$, Lemma~\ref{lem:skellam}), and the reported $\varepsilon$ should be read under this approximation. The coalition guarantee of the output-DP mode then ranges from $\varepsilon'=1.8\varepsilon$ at $\varepsilon=1$ to $2.5\varepsilon$ at $\varepsilon=8$. This exceeds the single-release ratio of Theorem~\ref{thm:dual}, because amplification is weaker at the smaller noise that the coalition faces.
Hyper-parameters were tuned on the non-private and coalition-DP runs at $\varepsilon=4$ and then fixed.

\subsection{Detection of Malicious Deviations}
\label{sec:eval-fidelity}

We injected every deviation of Table~\ref{tab:detect} into each of $\Srv_0,\Srv_1,\Srv_2$ (servers) or into one of five submissions (clients) for $w\in\{1,2,4\}$, with $\tau=2$.
All malicious clients were rejected and all honest clients accepted. Every server deviation aborted the round, including omitting its noise components or biasing them by $+1$. A client that signs different hash lists for different servers was rejected without aborting the round, at the cost of one additional server round, and the output equalled that of the same round without this client.
To check that the second weight vector is needed, we simulated a successful grinding attack. The client encodes a coordinate outside the range with one out-of-range digit $\delta_g$ and keeps its norm and slack consistent, and we force $\rho^{(1)}_g=0$. With $\tau=1$ this client is accepted, and with $\tau=2$ the proof for $\boldsymbol{\rho}^{(2)}$ rejects it.
We also ran one complete round of the full protocol with $20$ clients and $d=512$ ($k=12$, $w=4$), including three clients whose inputs exceed the norm bound $B$ (first row of Table~\ref{tab:detect}). The protocol rejected exactly these three clients, and its output matched, bit for bit, the closed form $\sum_{i\in\mathcal{V}}\mathbf{x}_i+\sum_\theta\boldsymbol{\eta}_\theta$, i.e., the sum of the accepted inputs plus the three PRF-derived noise components.

\begin{table}[t]
\centering
\caption{Detection rates of injected malicious deviations.}
\label{tab:detect}
\vspace{-2mm}
\footnotesize
\setlength{\tabcolsep}{4pt}
\renewcommand{\arraystretch}{0.95}
\begin{tabular}{lccc}
\toprule
Deviation & $w=1$ & $w=2$ & $w=4$ \\
\midrule
\multicolumn{4}{c}{Malicious client}\\
$\|\mathbf{x}\|_2>B$ with forged slack & 100\% & 100\% & 100\% \\
digit $\delta_g=\beta$    & 100\% & 100\% & 100\% \\
digit $\delta_g=p-1$  & 100\% & 100\% & 100\% \\
inconsistent slack digit & 100\% & 100\% & 100\% \\
tampered $P_1^{(1)}$, $P_1^{(2)}$, or $P_2$ & 100\% & 100\% & 100\% \\
$P_1^{(2)}$ built with the weights $\boldsymbol{\rho}^{(1)}$ & 100\% & 100\% & 100\% \\
digit $\delta_g=\beta$ with $\rho^{(1)}_g=0$ (grinding) & 100\% & 100\% & 100\% \\
inconsistent share copies & 100\% & 100\% & 100\% \\
different signed hash lists & 100\% & 100\% & 100\% \\ \hline
\multicolumn{4}{c}{Malicious server}\\
wrong value in challenge opening & 100\% & 100\% & 100\% \\
wrong hash in challenge opening & 100\% & 100\% & 100\% \\
wrong value in validation opening & 100\% & 100\% & 100\% \\
wrong local FLPCP query & 100\% & 100\% & 100\% \\
wrong value in aggregation opening & 100\% & 100\% & 100\% \\
wrong hash in aggregation opening & 100\% & 100\% & 100\% \\
wrong local aggregate & 100\% & 100\% & 100\% \\
bias $+1$ in its noise component & 100\% & 100\% & 100\% \\
omits its noise components & 100\% & 100\% & 100\% \\
wrong digest of the hash lists & 100\% & 100\% & 100\% \\
\midrule honest client accepted & 100\% & 100\% & 100\% \\

\bottomrule
\end{tabular}
\end{table}

\begin{figure*}[t]
\centering
\includegraphics{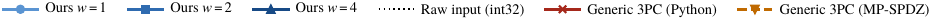}\\[1pt]
\begin{subfigure}[t]{0.245\textwidth}
\centering
\includegraphics[width=\linewidth]{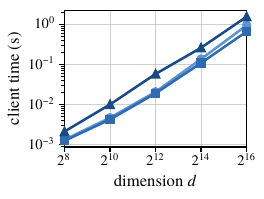}
\vspace{-5mm}
\caption{Client proving time}
\end{subfigure}\hfill
\begin{subfigure}[t]{0.245\textwidth}
\centering
\includegraphics[width=\linewidth]{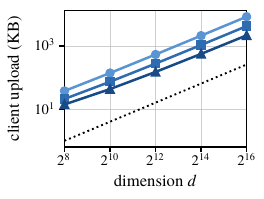}
\vspace{-5mm}
\caption{Client upload}
\end{subfigure}\hfill
\begin{subfigure}[t]{0.245\textwidth}
\centering
\includegraphics[width=\linewidth]{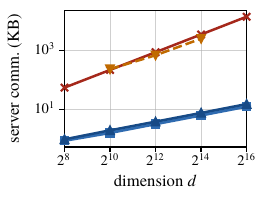}
\vspace{-5mm}
\caption{Server communication}
\end{subfigure}\hfill
\begin{subfigure}[t]{0.245\textwidth}
\centering
\includegraphics[width=\linewidth]{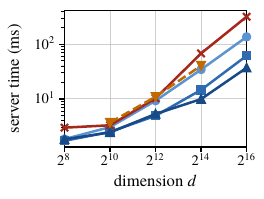}
\vspace{-5mm}
\caption{Server computation}
\end{subfigure}
\caption{Performance evaluation of \sys{}.
}
\label{fig:micro}
\end{figure*}

\begin{figure}[t]
\centering
\includegraphics[width=\columnwidth]{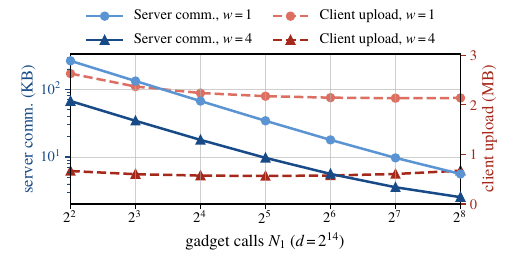}
\vspace{-5mm}
\caption{Effect of the number of gadget calls $N_1$.}
\label{fig:tradeoff}
\end{figure}

\subsection{Performance}

\textbf{Microbenchmarks.}
Fig.~\ref{fig:micro} reports per-client costs for $d$ from $2^8$ to $2^{16}$.
Validation traffic between servers (Fig.~\ref{fig:micro}(c)) grows as $O(\sqrt{d})$. At $d=2^{16}$, each server sends $14.9$\,KB per client with $w=4$, versus $13.6$\,MB for Generic~3PC, a $915\times$ reduction ($456\times$ at $d=2^{14}$). MP-SPDZ sends $2.45$\,MB per client at $d=2^{14}$, still $328\times$ more than \sys{}.
Prio3~\cite{vdaf} runs the same FLPCP but assumes honest servers. Each server sends its verifier share, with about as many elements as the values \sys{} opens, so robustness against a malicious server adds only one batched hash and the $\tau$ repeated values to the validation traffic. It doubles the client upload, because the share component that cannot be derived from a seed is sent to both of its holders.
Server computation (Fig.~\ref{fig:micro}(d)) is linear in $d$ but cheap: $37$\,ms per client at $d=2^{16}$ with $w=4$, $8.6\times$ less than Generic~3PC (Python) even before its communication. At $d=2^{14}$, \sys{} needs $10$\,ms per client and MP-SPDZ $41$\,ms.
The digit width trades client computation for upload (Fig.~\ref{fig:micro}(a) and (b)). At $d=2^{16}$, $w=4$ cuts the upload by $3.9\times$ ($8.5$\,MB$\to$$2.2$\,MB) for $1.6\times$ more client computation ($1.53$\,s vs.\ $0.94$\,s), while $w=2$ halves the upload and is even the fastest for the client ($0.65$\,s), because fewer digits outweigh the higher gadget degree.
The upload, dominated by the explicit share component, is $8.3\times$ a raw \texttt{int32} vector for $w=4$ at $d=2^{16}$.
In Fig.~\ref{fig:tradeoff}, server communication decreases as $1/N_1$ while the proof overhead in the upload grows as $(\beta+1)N_1$, so the square-root choice of the number of gadget calls $N_1$ balances the two.

\begin{figure*}[t]
\centering
\includegraphics{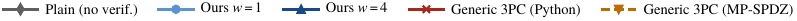}\\[1pt]
\begin{subfigure}[t]{0.245\textwidth}
\centering
\includegraphics[width=\linewidth]{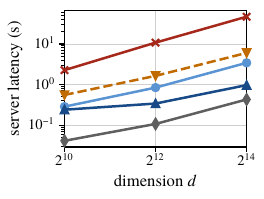}
\vspace{-4mm}
\caption{LAN, $n=100$}
\end{subfigure}\hfill
\begin{subfigure}[t]{0.245\textwidth}
\centering
\includegraphics[width=\linewidth]{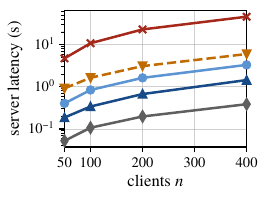}
\vspace{-4mm}
\caption{LAN, $d=4096$}
\end{subfigure}\hfill
\begin{subfigure}[t]{0.245\textwidth}
\centering
\includegraphics[width=\linewidth]{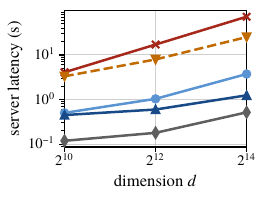}
\vspace{-4mm}
\caption{WAN, $n=100$}
\end{subfigure}\hfill
\begin{subfigure}[t]{0.245\textwidth}
\centering
\includegraphics[width=\linewidth]{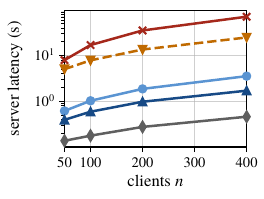}
\vspace{-4mm}
\caption{WAN, $d=4096$}
\end{subfigure}
\caption{Server-side latency of one aggregation round with three networked servers, vs.\ dimension $d$ (a, c) and vs.\ number of clients $n$ (b, d).}
\label{fig:net}
\end{figure*}

\begin{table*}[t]
\centering
\caption{End-to-end server latency (s) on LAN and WAN and data sent per server (MB). The last two rows use the model dimensions and expected cohort sizes $n_{\mathsf{s}}$ of FEMNIST and CIFAR-10, with both Generic 3PC baselines run with $50$ clients.}
\vspace{-2mm}
\label{tab:net}
\setlength{\tabcolsep}{3pt}
\begin{tabular}{rr ccc ccc ccc ccc ccc}
\toprule
& & \multicolumn{3}{c}{Plain (no verification)} & \multicolumn{3}{c}{\sys{} $w=1$} & \multicolumn{3}{c}{\sys{} $w=4$} & \multicolumn{3}{c}{Generic 3PC{, Python}~\cite{chida2018fast}} & \multicolumn{3}{c}{{Generic 3PC, MP-SPDZ}~\cite{keller2020mp}} \\
\cmidrule(lr){3-5}\cmidrule(lr){6-8}\cmidrule(lr){9-11}\cmidrule(lr){12-14}\cmidrule(lr){15-17}
$d$ & $n$ & LAN & WAN & MB & LAN & WAN & MB & LAN & WAN & MB & LAN & WAN & MB & LAN & WAN & MB \\
\midrule
1024 & 100 & 0.04 & 0.12 & 0.02 & 0.29 & 0.50 & 0.18 & 0.24 & 0.45 & 0.20 & 2.26 & 4.08 & 21.36 & 0.55 & 3.32 & 22.85 \\
4096 & 100 & 0.11 & 0.18 & 0.07 & 0.84 & 1.04 & 0.36 & 0.34 & 0.60 & 0.41 & 10.81 & 17.08 & 85.29 & 1.64 & 7.92 & 67.29 \\
16384 & 100 & 0.43 & 0.52 & 0.26 & 3.43 & 3.73 & 0.78 & 0.97 & 1.24 & 0.88 & 46.99 & 71.85 & 341.0 & 6.02 & 25.10 & 245.0 \\
4096 & 400 & 0.39 & 0.46 & 0.07 & 3.31 & 3.57 & 1.35 & 1.44 & 1.72 & 1.54 & 46.03 & 71.03 & 341.1 & 5.99 & 25.02 & 244.4 \\
\midrule
121246 & 500 & 25.16 & 25.66 & 1.94 & 193.52 & 192.14 & 9.79 & 41.65 & 43.35 & 11.12 & 1778 & 2504 & 12611 & 205.9 & 844.2 & 8746 \\
133898 & 1000 & 57.52 & 58.29 & 2.14 & 428.24 & 421.78 & 19.60 & 96.33 & 97.48 & 22.27 & 3914 & 5464 & 27853 & 453.3 & 1860.1 & 19306 \\
\bottomrule
\end{tabular}
\end{table*}

\textbf{End-to-end latency.}
Fig.~\ref{fig:net} and Table~\ref{tab:net} report the server-side latency of a complete round and the data sent by each server.
For $n=100$ and $d=16{,}384$, \sys{} ($w=4$) is $6.2\times$ (LAN) and $20\times$ (WAN) faster than Generic~3PC in MP-SPDZ, $49\times$ and $58\times$ faster than Generic~3PC in Python, and adds only $0.54$\,s to unverifiable aggregation (Plain) on the LAN.
The gap stems from communication. Each \sys{} server sends $0.88$\,MB, whereas the generic baselines send $245$--$341$\,MB, and even the semi-honest replicated protocol of MP-SPDZ sends $119$\,MB. With only three rounds, the WAN adds about $0.27$\,s. Latency grows linearly in $n$ (Fig.~\ref{fig:net}(b) and (d)).
Overall, verifying both inputs and noise against a malicious server costs $1.7$--$5.8\times$ the LAN latency of Plain and is still $2.3$--$6.2\times$ (LAN) and $7.4$--$20.2\times$ (WAN) faster than the same validation in MP-SPDZ.

\textbf{Scale of the FL experiments.}
The last two rows of Table~\ref{tab:net} run the full protocol with the model dimensions of our FL experiments and $n=n_{\mathsf{s}}$ submissions, the expected number of sampled clients per round.
Verification costs $1.7\times$ the latency of Plain, and all clients are accepted.
Each server sends only $11.1$ and $22.3$\,MB, so the WAN adds at most $1.7$\,s. For $w=1$, the LAN and WAN latencies differ by less than the variation between runs.
MP-SPDZ sends $8.7$ and $19.3$\,GB per server and is about $5\times$ slower on the LAN and $19\times$ slower on the WAN. Generic 3PC in Python sends $12.6$ and $27.9$\,GB and needs $30$ and $65$\,min on the LAN.
These rows use the default $k=8$, whereas the FL accuracy experiments use $k=16$.
Measured per client at these dimensions ($w=4$), $k=16$ increases the upload by $2.0\times$ (to $7.9$ and $8.7$\,MB), the proving time by $2.1$--$2.6\times$, the validation traffic by $1.3\times$, and the server computation by $1.8$--$1.9\times$. For $k=12$, the factors are $1.5\times$, $1.5$--$1.9\times$, $1.2\times$, and $1.4$--$1.5\times$.
The communication of the generic baselines also grows linearly in $k$ (Table~\ref{tab:complexity}).

\textbf{Full FL rounds.}
With secret self-sampling, the servers cannot tell sampled from unsampled clients, so in every round they validate the submissions of all $3{,}400$ and $4{,}761$ clients.
We therefore ran complete rounds of Plain and \sys{} in the exact FL configuration ($k=16$, $w=4$, $\tau=2$), in which $n_{\mathsf{s}}$ clients submit an update and all others a zero vector.
To fit in memory, each server discards the expanded shares after the consistency check and re-derives them from the seeds after the challenge. The messages are unchanged.
A round of \sys{} takes $11.0$ and $17.1$\,min on the LAN and $11.2$ and $17.4$\,min on the WAN, and all clients are accepted.
Plain takes $5.5$ and $9.7$\,min on the LAN and $5.5$ and $8.5$\,min on the WAN (its three CIFAR-10 LAN runs took $8.5$--$13.0$\,min), so verification costs $1.8$--$2.0\times$ the latency of Plain.
Each \sys{} server sends $93$ and $136$\,MB, against $1.9$ and $2.1$\,MB for Plain. The WAN adds only $10$--$13$\,s, since the local proof checks take $83$--$84\%$ of the round.
We did not run the generic baselines at this size.

\subsection{Empirical Privacy}
\label{sec:eval-privacy}

We audited DP with the canary test of~\cite{jagielski2020auditing,nasr2021adversary}. The corrupt server $\Srv_0$, which knows all other inputs and its two noise components, tries to distinguish whether a target contributing $B$ on one coordinate is present. We report the largest $\varepsilon$ lower bound certifiable with 95\% Clopper--Pearson confidence over thresholds.
Running the \emph{full protocol} $1{,}500$ times per world ($\varepsilon=2$, $d=4$, $w=2$) gives $\hat\varepsilon=0.67\le2$, and the empirical variance of the noise hidden from $\Srv_0$ is $1.84\times10^4$, against $1.89\times10^4$ predicted.
In the designated-noiser design of Fig.~\ref{fig:pilot}(a), omitting the noise yields $\hat\varepsilon\ge8.6$, whereas in \sys{} the same deviation aborts.

\subsection{Utility}
\label{sec:eval-utility}

\begin{figure}[t]
\centering
\includegraphics[width=\columnwidth]{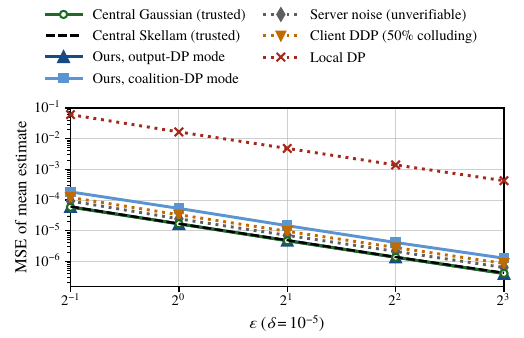}
\vspace{-4mm}
\caption{Distributed mean estimation ($n=1000$, $d=1024$).}
\label{fig:utility}
\end{figure}

\textbf{Distributed mean estimation.}
Fig.~\ref{fig:utility} shows the MSE of estimating the mean of $n=1000$ vectors in $\mathbb{R}^{1024}$ ($\|\cdot\|_2\le1$, quantised with scale $\gamma=64\sqrt{d}$ and conditional randomised rounding, $B=\lceil\gamma+\sqrt{d}\rceil$, and $k=12$, so no coordinate is clamped).
In output-DP mode, \sys{} matches the central Skellam mechanism with a trusted curator (and the continuous Gaussian within $4\%$) and additionally guarantees $\varepsilon'\approx1.8\varepsilon$ against a malicious server ({Theorem}~\ref{thm:dual}), e.g., $\varepsilon'=1.82$ for $\varepsilon=1$.
In coalition-DP mode, its MSE is $3\times$ the central one, as dictated by Theorem~\ref{thm:optimal}.
Unverifiable server noise, where each server adds $\sigma^2/2$ so that two honest servers suffice, has $1.5\times$ the central MSE, and client-side distributed DP tolerating $50\%$ colluding clients has $2\times$. Neither tolerates a malicious server that biases the noise (Fig.~\ref{fig:pilot}(b)) or validates inputs, and the latter loses its guarantee entirely when the server colludes with all other clients.
Local DP, the only alternative that needs no trust at all, is three orders of magnitude worse.

\begin{figure}[t]
\centering
\includegraphics{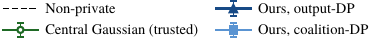}\\[1pt]
\begin{subfigure}[t]{0.49\columnwidth}
\centering
\includegraphics[width=\linewidth]{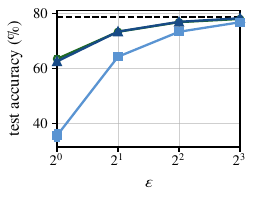}
\vspace{-4mm}
\caption{FEMNIST}
\end{subfigure}\hfill
\begin{subfigure}[t]{0.49\columnwidth}
\centering
\includegraphics[width=\linewidth]{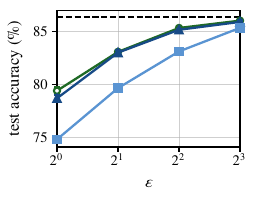}
\vspace{-4mm}
\caption{CIFAR-10}
\end{subfigure}
\caption{Client-level DP federated learning: accuracy vs.\ $\varepsilon$ over $T=200$ rounds (mean $\pm$ std over 3 seeds).
}
\label{fig:fl}
\end{figure}

\textbf{DP federated learning.}
Fig.~\ref{fig:fl} reports mean and standard deviation over three seeds. Non-private training reaches $78.8\%$ on FEMNIST and $86.4\%$ on CIFAR-10.
In output-DP mode, \sys{} tracks the trusted central Gaussian mechanism at every $\varepsilon$: $62.5\%$ vs.\ $63.5\%$ at $\varepsilon=1$ and $76.9\%$ vs.\ $76.8\%$ at $\varepsilon=4$ on FEMNIST, and $78.7\%$ vs.\ $79.4\%$ and $85.1\%$ vs.\ $85.3\%$ on CIFAR-10. A corrupt server holding two noise components faces $\varepsilon'=1.86,3.87,8.67,19.9$ on FEMNIST for $\varepsilon=1,2,4,8$ (Theorem~\ref{thm:dual}).
In coalition-DP mode, which guarantees the full $\varepsilon$ against a corrupt server, \sys{} loses $0.7$--$3.4\%$ for $\varepsilon\ge2$ on CIFAR-10 and $1.2$--$3.5\%$ for $\varepsilon\ge4$ on FEMNIST.
The price of the $3\times$ variance is pronounced only in the most noise-dominated regime, FEMNIST at $\varepsilon\le2$, where the per-round signal-to-noise ratio is lowest and accuracy is $64.3\%$ ($\varepsilon=2$) and $35.6\%$ ($\varepsilon=1$). Deployments that need coalition-DP there should enlarge the cohort size $n_{\mathsf{s}}$, which raises the per-round signal linearly while the required noise multiplier grows sub-linearly.

\textbf{Poisoning.}
In Table~\ref{tab:poison}, a fraction of the client population is malicious. Whenever sampled, a malicious client sends its quantised update negated and boosted by $100$ (a model-replacement attack).
Without input validation, $1\%$ malicious clients already destroy training: accuracy falls to $4.5\%$ on FEMNIST and $15.2\%$ on CIFAR-10, and training collapses entirely from $5\%$ on. The negated updates drive some runs below chance level ($0.3$--$0.6\%$ on CIFAR-10), while others end at a constant prediction ($10\%$), hence the large standard deviations.
\sys{} rejects every boosted submission, on average $5$--$100$ per round on FEMNIST and $10$--$200$ on CIFAR-10, matching the expected number of sampled attackers. Even with $20\%$ malicious clients, it stays within $1.7\%$ (FEMNIST) and $0.5\%$ (CIFAR-10) of the clean accuracy.
An \emph{adaptive} attacker that submits the largest admissible (norm-$B$) negated update is accepted by design, and its influence is bounded by the norm. Accuracy drops by at most $0.6\%$ at $5\%$, and by $4.3\%$ (FEMNIST) and $1.4\%$ (CIFAR-10) at $20\%$. Robust aggregation rules could address this residual on top of \sys{}.

\begin{table}[t]
\centering
\caption{Client-level DP-FL accuracy (\%) under poisoning ($\varepsilon=4$, output-DP mode, mean $\pm$ std over 3 seeds). ``rej.'' is the average number of rejected submissions per round.}
\label{tab:poison}
\vspace{-2mm}
\setlength{\tabcolsep}{3pt}
\begin{tabular}{llcccc}
\toprule
Dataset & Mal. & No validation & \sys{} & rej. & \sys{} (adaptive) \\
\midrule
\multirow{4}{*}{FEMNIST} & 1\% & 4.5$\pm$1.8 & 77.0$\pm$0.6 & 4.9 & 76.9$\pm$0.6 \\
 & 5\% & 3.6$\pm$2.2 & 76.7$\pm$0.6 & 25.1 & 76.3$\pm$0.6 \\
 & 10\% & 5.1$\pm$0.0 & 76.3$\pm$0.7 & 50.3 & 75.3$\pm$0.6 \\
 & 20\% & 3.4$\pm$2.1 & 75.2$\pm$0.7 & 99.8 & 72.6$\pm$1.0 \\
\midrule
\multirow{4}{*}{CIFAR-10} & 1\% & 15.2$\pm$0.6 & 85.2$\pm$0.1 & 10.0 & 85.2$\pm$0.1 \\
 & 5\% & 3.6$\pm$4.5 & 85.1$\pm$0.1 & 49.7 & 84.8$\pm$0.1 \\
 & 10\% & 3.7$\pm$4.5 & 84.8$\pm$0.2 & 100.2 & 84.5$\pm$0.2 \\
 & 20\% & 3.7$\pm$4.5 & 84.7$\pm$0.2 & 200.3 & 83.8$\pm$0.3 \\

\bottomrule
\end{tabular}
\end{table}

\section{Conclusion}
\label{sec:conclusion}

We showed that the trust placed in noise generators and input providers is the weak point of distributed DP and that it can be removed at almost no cost.
\sys{} verifies Skellam noise for free through the redundancy of replicated secret sharing, provably with the minimal variance overhead for this class of protocols, and validates client inputs with a distributed fully linear proof whose verification remains sound against a malicious server.
Clients send one message, servers run three rounds, and verification costs $1.7$--$5.8\times$ the LAN latency of unverifiable aggregation, with the smallest overhead at the largest dimension. It is $2.3$--$6.2\times$ faster on a LAN and $7.4$--$20.2\times$ faster on a WAN than the same validation in an optimised maliciously secure MPC framework.

\bibliographystyle{IEEEtran}
\bibliography{refs}

@inproceedings{mcmahan2017communication,
  author={Brendan McMahan and Eider Moore and Daniel Ramage and Seth Hampson and Blaise Ag{\"u}era y Arcas},
  title={Communication-Efficient Learning of Deep Networks from Decentralized Data},
  booktitle={Proceedings of the International Conference on Artificial Intelligence and Statistics},
  pages={1273--1282},
  year={2017}
}

@inproceedings{fan2025boosting,
  title={Boosting Gradient Leakage Attacks: Data Reconstruction in Realistic {FL} Settings},
  author={Fan, Mingyuan and Wang, Fuyi and Chen, Cen and Zhou, Jianying},
  booktitle={USENIX Security Symposium},
  pages={2985--3004},
  year={2025}
}

@inproceedings{bonawitz2017practical,
  author={Keith Bonawitz and Vladimir Ivanov and Ben Kreuter and Antonio Marcedone and H. Brendan McMahan and Sarvar Patel and Daniel Ramage and Aaron Segal and Karn Seth},
  title={Practical Secure Aggregation for Privacy-Preserving Machine Learning},
  booktitle={Proceedings of the ACM SIGSAC Conference on Computer and Communications Security},
  pages={1175--1191},
  year={2017}
}

@inproceedings{bell2020secure,
  author={James Henry Bell and Kallista A. Bonawitz and Adri{\`a} Gasc{\'o}n and Tancr{\`e}de Lepoint and Mariana Raykova},
  title={Secure Single-Server Aggregation with (Poly)Logarithmic Overhead},
  booktitle={Proceedings of the ACM SIGSAC Conference on Computer and Communications Security},
  pages={1253--1269},
  year={2020}
}

@inproceedings{corrigan2017prio,
  author={Henry Corrigan-Gibbs and Dan Boneh},
  title={Prio: Private, Robust, and Scalable Computation of Aggregate Statistics},
  booktitle={Proceedings of the USENIX Symposium on Networked Systems Design and Implementation},
  pages={259--282},
  year={2017}
}

@inproceedings{canonne2020discrete,
  author={Cl{\'e}ment L. Canonne and Gautam Kamath and Thomas Steinke},
  title={The Discrete {G}aussian for Differential Privacy},
  booktitle={Advances in Neural Information Processing Systems},
  pages={15676--15688},
  year={2020}
}

@inproceedings{kairouz2021distributed,
  author={Peter Kairouz and Ziyu Liu and Thomas Steinke},
  title={The Distributed Discrete {G}aussian Mechanism for Federated Learning with Secure Aggregation},
  booktitle={International Conference on Machine Learning},
  pages={5201--5212},
  year={2021}
}

@inproceedings{agarwal2021skellam,
  author={Naman Agarwal and Peter Kairouz and Ziyu Liu},
  title={The {S}kellam Mechanism for Differentially Private Federated Learning},
  booktitle={Advances in Neural Information Processing Systems},
  pages={5052--5064},
  year={2021}
}

@inproceedings{dwork2006calibrating,
  author={Cynthia Dwork and Frank McSherry and Kobbi Nissim and Adam D. Smith},
  title={Calibrating Noise to Sensitivity in Private Data Analysis},
  booktitle={Proceedings of the Theory of Cryptography Conference},
  series={Lecture Notes in Computer Science},
  volume={3876},
  pages={265--284},
  year={2006}
}

@article{wei2020federated,
  author={Kang Wei and Jun Li and Ming Ding and Chuan Ma and Howard H. Yang and Farhad Farokhi and Shi Jin and Tony Q. S. Quek and H. Vincent Poor},
  title={Federated Learning With Differential Privacy: Algorithms and Performance Analysis},
  journal={IEEE Transactions on Information Forensics and Security},
  volume={15},
  pages={3454--3469},
  year={2020}
}

@inproceedings{stevens2022efficient,
  author={Timothy Stevens and Christian Skalka and Christelle Vincent and John Ring and Samuel Clark and Joseph Near},
  title={Efficient Differentially Private Secure Aggregation for Federated Learning via Hardness of Learning with Errors},
  booktitle={USENIX Security Symposium},
  pages={1379--1395},
  year={2022}
}

@inproceedings{roychowdhury2020crypte,
  author={Amrita Roy Chowdhury and Chenghong Wang and Xi He and Ashwin Machanavajjhala and Somesh Jha},
  title={Crypt$\epsilon$: Crypto-Assisted Differential Privacy on Untrusted Servers},
  booktitle={Proceedings of the ACM SIGMOD International Conference on Management of Data},
  pages={603--619},
  year={2020}
}

@inproceedings{bohler2020secure,
  author={Jonas B{\"o}hler and Florian Kerschbaum},
  title={Secure Multi-Party Computation of Differentially Private Median},
  booktitle={USENIX Security Symposium},
  pages={2147--2164},
  year={2020}
}

@inproceedings{boneh2019zero,
  author={Dan Boneh and Elette Boyle and Henry Corrigan-Gibbs and Niv Gilboa and Yuval Ishai},
  title={Zero-Knowledge Proofs on Secret-Shared Data via Fully Linear {PCPs}},
  booktitle={Proceedings of the Annual International Cryptology Conference},
  series={Lecture Notes in Computer Science},
  volume={11694},
  pages={67--97},
  year={2019}
}

@inproceedings{bell2023acorn,
  author={James Bell and Adri{\`a} Gasc{\'o}n and Tancr{\`e}de Lepoint and Baiyu Li and Sarah Meiklejohn and Mariana Raykova and Cathie Yun},
  title={{ACORN}: Input Validation for Secure Aggregation},
  booktitle={USENIX Security Symposium},
  pages={4805--4822},
  year={2023}
}

@inproceedings{rathee2023elsa,
  author={Mayank Rathee and Conghao Shen and Sameer Wagh and Raluca Ada Popa},
  title={{ELSA}: Secure Aggregation for Federated Learning with Malicious Actors},
  booktitle={IEEE Symposium on Security and Privacy},
  pages={1961--1979},
  year={2023}
}

@inproceedings{lycklama2023rofl,
  author={Hidde Lycklama and Lukas Burkhalter and Alexander Viand and Nicolas K{\"u}chler and Anwar Hithnawi},
  title={{RoFL}: Robustness of Secure Federated Learning},
  booktitle={IEEE Symposium on Security and Privacy},
  pages={453--476},
  year={2023}
}

@inproceedings{dwork2006our,
  author={Cynthia Dwork and Krishnaram Kenthapadi and Frank McSherry and Ilya Mironov and Moni Naor},
  title={Our Data, Ourselves: Privacy via Distributed Noise Generation},
  booktitle={Proceedings of the Annual International Conference on the Theory and Applications of Cryptographic Techniques},
  series={Lecture Notes in Computer Science},
  volume={4004},
  pages={486--503},
  year={2006}
}

@inproceedings{champion2019securely,
  author={Jeffrey Champion and abhi shelat and Jonathan Ullman},
  title={Securely Sampling Biased Coins with Applications to Differential Privacy},
  booktitle={Proceedings of the ACM SIGSAC Conference on Computer and Communications Security},
  pages={603--614},
  year={2019}
}

@inproceedings{eriguchi2021efficient,
  author={Reo Eriguchi and Atsunori Ichikawa and Noboru Kunihiro and Koji Nuida},
  title={Efficient Noise Generation to Achieve Differential Privacy with Applications to Secure Multiparty Computation},
  booktitle={Proceedings of the International Conference on Financial Cryptography and Data Security},
  series={Lecture Notes in Computer Science},
  volume={12674},
  pages={271--290},
  year={2021}
}

@inproceedings{jagielski2020auditing,
  author={Matthew Jagielski and Jonathan R. Ullman and Alina Oprea},
  title={Auditing Differentially Private Machine Learning: How Private is Private {SGD}?},
  booktitle={Advances in Neural Information Processing Systems},
  year={2020}
}

@inproceedings{nasr2021adversary,
  author={Milad Nasr and Shuang Song and Abhradeep Thakurta and Nicolas Papernot and Nicholas Carlini},
  title={Adversary Instantiation: Lower Bounds for Differentially Private Machine Learning},
  booktitle={IEEE Symposium on Security and Privacy},
  pages={866--882},
  year={2021}
}

@inproceedings{chen2023fedward,
  title={{Fedward}: Flexible Federated Backdoor Defense Framework with Non-{IID} Data},
  author={Chen, Z. and Wang, Fuyi and Zheng, Z. and Liu, X. and Lin, Y.},
  booktitle={Proceedings of the IEEE International Conference on Multimedia and Expo},
  pages={348--353},
  year={2023}
}

@inproceedings{long2024fedcl,
  title={{FedCL}: Detecting Backdoor Attacks in Federated Learning with Confidence Levels},
  author={Long, J. and Chen, Z. and Wang, Fuyi and Cai, J. and Liu, X.},
  booktitle={Proceedings of the IEEE International Conference on Multimedia and Expo},
  pages={1--6},
  year={2024}
}

@inproceedings{wei2023securely,
  title={Securely Sampling Discrete {G}aussian Noise for Multi-Party Differential Privacy},
  author={Wei, Chengkun and Yu, Ruijing and Fan, Yuan and Chen, Wenzhi and Wang, Tianhao},
  booktitle={Proceedings of the ACM SIGSAC Conference on Computer and Communications Security},
  pages={2262--2276},
  year={2023}
}

@inproceedings{fu2024benchmarking,
  title={Benchmarking Secure Sampling Protocols for Differential Privacy},
  author={Fu, Yucheng and Wang, Tianhao},
  booktitle={Proceedings of the ACM SIGSAC Conference on Computer and Communications Security},
  year={2024}
}

@inproceedings{franzese2025secure,
  title={Secure Noise Sampling for Differentially Private Collaborative Learning},
  author={Franzese, Olive and Fang, Congyu and Garg, Radhika and Jha, Somesh and Papernot, Nicolas and Wang, Xiao and Dziedzic, Adam},
  booktitle={Proceedings of the ACM SIGSAC Conference on Computer and Communications Security},
  year={2025}
}

@article{keeler2023dprio,
  title={{DPrio}: Efficient Differential Privacy with High Utility for {Prio}},
  author={Keeler, Dana and Komlo, Chelsea and Lepert, Emily and Veitch, Shannon and He, Xi},
  journal={Proceedings on Privacy Enhancing Technologies},
  volume={2023},
  number={3},
  pages={375--390},
  year={2023}
}

@article{sun2025vddp,
  title={{VDDP}: Verifiable Distributed Differential Privacy under the Client-Server-Verifier Setup},
  author={Sun, Haochen and He, Xi},
  journal={arXiv preprint arXiv:2504.21752},
  year={2025}
}

@inproceedings{biswas2023interactive,
  author={Ari Biswas and Graham Cormode},
  title={Interactive Proofs for Differentially Private Counting},
  booktitle={Proceedings of the ACM SIGSAC Conference on Computer and Communications Security},
  pages={1919--1933},
  year={2023}
}

@inproceedings{ma2023flamingo,
  author={Yiping Ma and Jess Woods and Sebastian Angel and Antigoni Polychroniadou and Tal Rabin},
  title={Flamingo: Multi-Round Single-Server Secure Aggregation with Applications to Private Federated Learning},
  booktitle={IEEE Symposium on Security and Privacy},
  pages={477--496},
  year={2023}
}

@misc{vdaf,
  author={Richard L. Barnes and David Cook and Christopher Patton and Phillipp Schoppmann},
  title={Verifiable Distributed Aggregation Functions},
  howpublished={IRTF CFRG Internet-Draft draft-irtf-cfrg-vdaf},
  year={2024}
}

@article{shu2026trustworthy,
  title={A Trustworthy Federated Learning Framework for Joint Privacy and {Byzantine} Resilience},
  author={Shu, J. and Hu, Z. and Wang, Fuyi and He, Y. and Lu, H. and Tian, Z.},
  journal={IEEE Internet of Things Journal},
  year={2026}
}

@inproceedings{wang2024cryptgraph,
  title={CryptGraph: An Efficient Privacy-Enhancing Solution for Accurate Shortest Path Retrieval in Cloud Environments},
  author={Wang, Fuyi and Chen, Zekai and Pan, Lei and Zhang, Leo Yu and Zhou, Jianying},
  booktitle={Proceedings of the 19th ACM Asia Conference on Computer and Communications Security (ASIA CCS)},
  year={2024},
  publisher={ACM}
}

@inproceedings{addanki2022prio+,
  author={Surya Addanki and Kevin Garbe and Eli Jaffe and Rafail Ostrovsky and Antigoni Polychroniadou},
  title={Prio+: Privacy Preserving Aggregate Statistics via Boolean Shares},
  booktitle={Proceedings of the International Conference on Security and Cryptography for Networks},
  series={Lecture Notes in Computer Science},
  volume={13409},
  pages={516--539},
  year={2022}
}

@article{gai2025robust,
  author={Keke Gai and Dongjue Wang and Jing Yu and Liehuang Zhu and Weizhi Meng},
  title={A Scheme of Robust Privacy-Preserving Multi-Party Computation via Public Verification},
  journal={IEEE Transactions on Dependable and Secure Computing},
  volume={22},
  number={5},
  pages={4896--4910},
  year={2025}
}

@inproceedings{agarwal2018cpsgd,
  author={Naman Agarwal and Ananda Theertha Suresh and Felix X. Yu and Sanjiv Kumar and Brendan McMahan},
  title={{cpSGD}: Communication-Efficient and Differentially-Private Distributed {SGD}},
  booktitle={Advances in Neural Information Processing Systems},
  pages={7575--7586},
  year={2018}
}

@inproceedings{araki2016high,
  author={Toshinori Araki and Jun Furukawa and Yehuda Lindell and Ariel Nof and Kazuma Ohara},
  title={High-Throughput Semi-Honest Secure Three-Party Computation with an Honest Majority},
  booktitle={Proceedings of the ACM SIGSAC Conference on Computer and Communications Security},
  pages={805--817},
  year={2016}
}

@inproceedings{cramer2005share,
  author={Ronald Cramer and Ivan Damg{\aa}rd and Yuval Ishai},
  title={Share Conversion, Pseudorandom Secret-Sharing and Applications to Secure Computation},
  booktitle={Proceedings of the Theory of Cryptography Conference},
  series={Lecture Notes in Computer Science},
  volume={3378},
  pages={342--362},
  year={2005}
}

@inproceedings{mironov2017renyi,
  author={Ilya Mironov},
  title={R{\'e}nyi Differential Privacy},
  booktitle={Proceedings of the IEEE Computer Security Foundations Symposium},
  pages={263--275},
  year={2017}
}

@inproceedings{chida2018fast,
  author={Koji Chida and Daniel Genkin and Koki Hamada and Dai Ikarashi and Ryo Kikuchi and Yehuda Lindell and Ariel Nof},
  title={Fast Large-Scale Honest-Majority {MPC} for Malicious Adversaries},
  booktitle={Proceedings of the Annual International Cryptology Conference},
  series={Lecture Notes in Computer Science},
  volume={10993},
  pages={34--64},
  year={2018}
}

@inproceedings{wang2024trustmis,
  title={{Trustmis}: Trust-Enhanced Inference Framework for Medical Image Segmentation},
  author={Wang, Fuyi and Ouyang, J. and Pan, L. and Zhang, L. Y. and Liu, X. and Wang, Y. and Doss, R.},
  booktitle={Proceedings of the European Conference on Artificial Intelligence},
  year={2024}
}

@inproceedings{wang2022towards,
  title={Towards Privacy-Preserving Neural Architecture Search},
  author={Wang, Fuyi and Zhang, L. Y. and Pan, L. and Hu, S. and Doss, R.},
  booktitle={Proceedings of the IEEE Symposium on Computers and Communications},
  pages={1--6},
  year={2022}
}

@inproceedings{mironov2009computational,
  author={Ilya Mironov and Omkant Pandey and Omer Reingold and Salil P. Vadhan},
  title={Computational Differential Privacy},
  booktitle={Proceedings of the Annual International Cryptology Conference},
  series={Lecture Notes in Computer Science},
  volume={5677},
  pages={126--142},
  year={2009}
}

@inproceedings{keller2020mp,
  author={Marcel Keller},
  title={{MP-SPDZ}: A Versatile Framework for Multi-Party Computation},
  booktitle={Proceedings of the ACM SIGSAC Conference on Computer and Communications Security},
  pages={1575--1590},
  year={2020}
}

@inproceedings{chen2023fedcml,
  title={{FedCML}: Federated Clustering Mutual Learning with Non-{IID} Data},
  author={Chen, Z. and Wang, Fuyi and Yu, S. and Liu, X. and Zheng, Z.},
  booktitle={Proceedings of the International European Conference on Parallel and Distributed Computing},
  pages={623--636},
  year={2023}
}

@inproceedings{tramer2021differentially,
  title={Differentially Private Learning Needs Better Features (or Much More Data)},
  author={Tram{\`e}r, Florian and Boneh, Dan},
  booktitle={International Conference on Learning Representations},
  year={2021}
}

@inproceedings{he2016deep,
  title={Deep Residual Learning for Image Recognition},
  author={He, Kaiming and Zhang, Xiangyu and Ren, Shaoqing and Sun, Jian},
  booktitle={Proceedings of the IEEE Conference on Computer Vision and Pattern Recognition},
  pages={770--778},
  year={2016}
}

@IEEEtranBSTCTL{IEEEexample:BSTcontrol,
  CTLuse_forced_etal={yes},
  CTLmax_names_forced_etal={6},
  CTLnames_show_etal={1}
}

\end{document}